\PassOptionsToPackage{hyphens}{url}\documentclass[paper]{JFM-FLM_Au}
\usepackage{amsmath,amssymb}
\usepackage{graphicx}
\usepackage{booktabs,array,tabularx}
\usepackage{xcolor}
\providecommand{\backsection}[2][]{\par\medskip\noindent{\itshape #1.} #2\par}

\lefttitle{M. Jadidi}
\righttitle{Inertial drag and flow deflection in porous lattices}
\title{Inertial drag and flow deflection in rotated and graded porous lattices}
\author{Mohammad Jadidi\aff{1}}
\affiliation{\aff{1}School of Civil, Aerospace and Design Engineering, University of Bristol, Bristol BS8 1TR, UK}
\corresau{Mohammad Jadidi, \href{mailto:m.jadidi@bristol.ac.uk}{m.jadidi@bristol.ac.uk}}
\ExplSyntaxOn\cs_generate_variant:Nn\str_replace_all:Nnn{Nnx}
\NewDocumentCommand{\refdoi}{m}{\group_begin:\str_set:Nn\l_tmpa_str{#1}
  \str_replace_all:Nnx\l_tmpa_str{<}{\c_percent_str 3C}\str_replace_all:Nnx\l_tmpa_str{>}{\c_percent_str 3E}
  \str_set:Nx\l_tmpa_str{https://doi.org/\str_use:N\l_tmpa_str}\str_set:Nn\l_tmpb_str{#1}
  \use:c{hyper@linkurl}{doi:\str_map_inline:Nn\l_tmpb_str{\str_case:nnF{##1}{{<}{\textless}{>}{\textgreater}{/}{/\allowbreak}{-}{-\allowbreak}{_}{\textunderscore}}{##1}}}{\l_tmpa_str}\group_end:}
\ExplSyntaxOff
\newcommand{\nlat}{518}
\newcommand{\nrun}{2310}
\newcommand{\nresc}{175}
\newcommand{\rescmax}{1.3}
\newcommand{\lesmed}{11}

\newcommand{\machq}{87}
\newcommand{\nscale}{213}
\newcommand{\nscalein}{145}
\newcommand{\nscalelow}{74}
\makeatletter
\def\jfmpagenum{{\cppagefont\thepage}}
\def\ps@headings{\let\@mkboth\markboth
  \def\@oddhead{\hfill{\itshape\@righttitle}\hfill}\def\@evenhead{\hfill{\itshape\@lefttitle}\hfill}%
  \def\@oddfoot{\hbox to \textwidth{\hfill\jfmpagenum}}\def\@evenfoot{\hbox to \textwidth{\jfmpagenum\hfill}}%
  \def\sectionmark##1{\markboth{##1}{}}\def\subsectionmark##1{\markright{##1}}}
\def\ps@titlepage{\leftskip\z@\let\@mkboth\@gobbletwo\vfuzz=5\p@
  \def\@oddhead{}\def\@evenhead{}\def\@oddfoot{\hbox to \textwidth{\hfill\jfmpagenum}}\def\@evenfoot{\@oddfoot}%
  \def\sectionmark##1{}\def\subsectionmark##1{}}
\def\@maketitle{\newpage\vspace*{10\p@}%
 {\flushleft{\titlefont\@title\par}\vspace*{23.5\p@}%
  {\normalfont\authorfont\fontswitch\bfseries\baselineskip=12\p@\lowercase{\@author}\par}\vspace*{2\p@}%
  {\normalfont\small\@affiliation\par\vspace*{2pt}}%
  \ifx\@corresau\empty\else{\normalfont\small\@corresau\par}\fi}}
\makeatother
\begin{document}
\maketitle
\begin{abstract}
The resistance of porous lattices is commonly estimated from uniform structures with flow along a principal axis. The applicability of these estimates to rotated and graded lattices remains uncertain. Pore-resolved simulations are performed for six triply periodic networks over their connected porosity ranges and cell Reynolds numbers up to 1000. In uniform lattices, inertia introduces a directional dependence of drag and deflects the mean flow from the applied force. At weak inertia, cubic symmetry yields a drag--deflection rule that determines both quantities in arbitrary directions from the drag along a principal axis and a face diagonal. At higher Reynolds numbers, the low resistance of the axis-aligned Primitive and I-WP networks is associated with kinetic-energy carry-over between successive constrictions. At a Reynolds number of 300 and a porosity of 0.65, rotation through $45^\circ$ reduces the carry-over length from 3.6 to 1.4 cells in the Primitive and from 2.7 to 0.7 in the I-WP. In graded lattices, two criteria for local equilibrium are proposed from the change of resistance between constrictions and the ratio of carry-over length to gradient period. Across 213 simulations with streamwise gradients, the median drag error of a layered-medium model is 3\,\% when both criteria are satisfied and 22\,\% otherwise. Oblique gradients deflect the flow by up to $44^\circ$. Accounting for inertia and the local flow direction within each layer reduces the median deflection error from 5--$6^\circ$ to less than $1^\circ$.
\end{abstract}

\section{Introduction}\label{sec:intro}

Additive manufacturing has made the pore space of a porous solid a design variable \citep{Feng2022}, for which triply periodic minimal surfaces (TPMS) are widely used because an analytical function prescribes the shape of every pore and throat \citep{AlKetan2019,Feng2022}. Lattices based on these surfaces are proposed for heat exchangers, catalytic supports and bone scaffolds \citep{AlKetan2019}, and they are also studied as transpiration-cooled walls \citep{Son2025}.

Current knowledge of their drag derives almost entirely from uniform lattices with the flow aligned with a cell axis. For such lattices, simulations have mapped the permeability and the inertial drag of single cells \citep{JungTorquato2005,Rathore2022,Gajetti2025}, and experiments have identified two types of behaviour. The sheet Gyroid of \citet{Kim2026} follows the Darcy--Forchheimer law and resembles a packed bed, whereas their sheet Primitive and I-WP network contain straight open paths and behave differently. In these two lattices the friction factor passes through a minimum and rises again before levelling off, and it can lie well below that of packed spheres. The Diamond networks of \citet{Hawken2023} show no such reduction, since their friction factor levels off at high Reynolds number and, at low porosity, exceeds that of a packed bed.

Manufactured components, however, are often functionally graded in porosity or oriented at an angle to the flow. Grading changes the permeability of bone scaffolds \citep{Zhianmanesh2019,Bratsun2024}, and the orientation of the lattice affects both the pressure drop within its pores \citep{ZhangT2023} and the cooling of a porous wall \citep{Son2025}. Rotation and grading introduce three parameters that are absent from the uniform, aligned cell, namely the angle between the driving force and the cell axes, the angle between the force and the porosity gradient, and the sign of that gradient. The sign is defined as positive when the porosity rises in the direction of the force. The present paper addresses two questions about their influence. Why is the low drag of a lattice confined to particular orientations, and under which conditions does a graded lattice behave as a stack of uniform layers?

The effect of orientation originates in inertia. The permeability tensor of a cubic lattice is isotropic, so that in creeping flow the drag is independent of direction and the mean flow is parallel to the applied force. At finite Reynolds number this isotropy is lost, as several ordered media demonstrate. The drag of ordered arrays of cylinders depends on the flow direction \citep{Edwards1990,KochLadd1997}, and in a dense cubic array of spheres the inertial coefficient increases twentyfold between the axis and the face diagonal \citep{HillKochLadd2001b}. In a network model of a sandstone this coefficient differs by a factor of five between the three axes, whereas the permeability differs by only 2.4 \citep{BalhoffWheeler2009}. Measurements in strut lattices give the lowest friction along the widest straight passages \citep{Roper2013}, and in a strut lattice without cubic symmetry the friction along one cell axis is more than three times that along another \citep{Bernardini2026}. For two-dimensional arrays, \citet{Agnaou2017} attributed the weaker inertial correction along the axis to nearly straight streamlines, along which the kinetic energy changes little. Inertia also deflects the mean flow from the mean pressure gradient \citep{KochLadd1997,Firdaouss2000,Lasseux2011}, even in a regular array of sand inclusions in gravel in which each material obeys the isotropic law of Forchheimer \citep{Auriault2007}. A Darcy--Forchheimer law with constant tensors cannot represent these effects, and \citet{Aghaei2024} therefore made the inertial tensor a fitted function of direction for arrays of squares and cylinders.

Most of these studies are two-dimensional, and few relate the drag to the deflection, although \citet{Bendali2025} described both with one fourth-order tensor for two-dimensional arrays at weak inertia. In the expansion of \citet{To2016} for square arrays of cylinders, a single coefficient governs both the directional variation of the flow along the force and the flow across it. Symmetry suggests that the relation is more general, because the leading inertial correction is cubic in the velocity \citep{MeiAuriault1991,Firdaouss1997,SkjetneAuriault1999} and the symmetry of the medium restricts its form. \citet{KimLee2001} showed that four constants remain for arrays of elliptic cylinders and fitted them to simulations, without relating the drag to the deflection. In non-Newtonian creeping flow the force is the gradient of a dissipation potential \citep{Orgeas2007}, so that its transverse component follows from the angular variation of the drag. The same concept has been used to construct non-Darcy laws \citep{RussoSpena2001}. In a cubic lattice with weak inertia, the drag along two directions should therefore determine the deflection, and the point group should determine whether the flow can leave the plane of the force. To our knowledge, neither has been demonstrated for inertial flow through a three-dimensional lattice, and \citet{Pauthenet2018} explicitly left the transverse force in ordered three-dimensional media to future work.

For TPMS lattices, existing studies of the flow direction concern turbulent or confined flow, or report the velocity without the drag. The magnetic resonance measurements of \citet{Merbach2026} show that rotating a Gyroid by $45^\circ$ removes its fastest streams, but the accompanying change of the drag was not reported. \citet{ZhangT2023} computed the pressure drop of the Gyroid and the Diamond between plates one cell apart, at five angles and one turbulent Reynolds number. For turbulent flow of carbon dioxide through sheet lattices, \citet{LiXiaolong2026} found that the pressure drop at $45^\circ$ is higher than along the axis in the Diamond, the Primitive and the I-WP, but lower in the Gyroid. \citet{Piatti2026} rotated sheet-network lattices about the flow axis, which changes the angle at which the lattice meets the walls but not the direction of the flow within it. They attributed the resulting change of permeability to the walls and noted that the inertial drag may depend on the orientation even without them. \citet{Rusnak2026} resolved turbulent flow through the Gyroid, the Diamond and the Fischer--Koch~S and left the influence of the flow angle open. The Reynolds number at which the drag of these lattices becomes direction-dependent, and the mechanism responsible, thus remain unknown.

For graded lattices the usual approach is a layered-medium model, which assumes local equilibrium. Each thin layer is assigned the drag of an infinite uniform lattice of the same porosity, and the layers are combined in series or in parallel. In Stokes flow this model is the leading order of homogenisation for a slowly varying porosity \citep{Dalwadi2015}, with corrections when the separation of scales is poor \citep{Auriault2005}. For turbulent flow through strut lattices of porosity between 0.70 and 0.95, it reproduced the pressure drop of step and continuous gradients within 4\,\% \citep{ZhangZ2025}.

Such agreement demonstrates that the model can be accurate but does not establish when, or why, it loses accuracy. In a cooled wall the same type of gradient raised the injection pressure up to elevenfold in the Primitive, but by at most 12\,\% in the Gyroid \citep{ZhangZeyu2027}. A possible cause is the lack of scale separation, since the porosity of a printed lattice can change within one or two cells, while the jets that issue from a throat can persist through several cells. Over this distance the jets retain part of the kinetic energy acquired at the throat, which is referred to as kinetic-energy carry-over (memory of the flow). The distance over which it acts, the spacing between constrictions and a short gradient period are then of similar magnitude.

The orientation and the sign of the gradient introduce further effects. For layers that each obey Forchheimer's law, closed-form solutions exist for flow across and along the layers \citep{Auriault2007,Lenci2022}, with an effective inertial coefficient that is constant in the first case and decreases with the Reynolds number in the second \citep{Fourar2005}. The intermediate, oblique case, in which the flow is deflected and crosses each layer at a different angle, appears not to have been treated. The sign of the gradient matters because, in the presence of inertia, forward and reversed flow through pores that open gradually and close abruptly are different problems. The injection pressure of a graded Primitive wall one cell thick differed by a factor of 1.4 between the two directions \citep{ZhangZeyu2027}, and flow reversal changes the nonlinear part of the drag in arrays and packings of asymmetric grains \citep{McClure2010,Dye2013}. The order in the Reynolds number at which the sign first affects the drag of a graded lattice has not been established.

The present work addresses the two questions with a consistent set of pore-resolved simulations, ranging from creeping flow to unsteady inertial flow at a cell Reynolds number of 1000. Six TPMS networks are considered, namely the Gyroid, Diamond, Fischer--Koch~S, Primitive, I-WP and Neovius, each over the widest range of porosity in which both the solid and the resolved pore space remain connected. The gradient is oriented at five angles to the applied force, with both signs, and its period extends over 2 to 32 cells.

At finite inertia, both phenomena are governed by a common length scale that characterises the distance over which kinetic energy acquired at a constriction is retained by the flow. This carry-over length, defined here as the distance over which the flow dissipates an amount of energy equal to the kinetic energy that it transports, has to our knowledge not previously been computed for a three-dimensional lattice.

The first question is considered in two regimes. At weak inertia, lattice symmetry determines the angular dependence of the inertial correction, which leads to a drag--deflection rule free of fitted constants. This rule yields the drag and the deflection in any direction from drag measurements along two independent orientations. It applies to any lattice of cubic symmetry, and the same argument identifies the lattices in which an out-of-plane flow is permitted. At higher Reynolds number, where this expansion no longer holds, the drag is instead interpreted through the kinetic-energy budget of the jets between successive throats. Along the axis of the Primitive and the I-WP kinetic energy is retained over several lattice cells, and rotation shortens this distance. The same budget accounts for the increase of the friction factor that \citet{Kim2026} observed in aligned lattices with straight open paths.

The second question leads to two conditions, which are tested against all streamwise gradients of the data set. The constrictions must sample the porosity profile finely, and the carry-over length must be short compared with the gradient period. For an oblique gradient, each layer must in addition be assigned the resistance corresponding to its local flow direction, which extends the layered-medium model to the oblique case. Two supporting results are given in the supplementary material. These are the order in the Reynolds number at which the sign of a gradient enters and an estimate of the drag and the deflection from creeping flow and the pore geometry.

Section~\ref{sec:lattices} describes the lattices and the simulations, and \S\,\ref{sec:theory} derives the predictions of symmetry and local equilibrium, against which the simulations are subsequently tested. Rotated lattices are treated in \S\,\ref{sec:turned}, streamwise and transverse gradients in \S\,\ref{sec:graded} and oblique gradients in \S\,\ref{sec:oblique}, followed by the period and the sign of the gradient in \S\,\ref{sec:sense}. The findings are discussed in relation to earlier work in \S\,\ref{sec:discussion}, and conclusions are drawn in \S\,\ref{sec:conclusions}. The supplementary material contains the numerical checks, the drag of the uniform lattices, the theory and simulations of the sign of the gradient, and the estimate from creeping flow.
\section{Lattices and flow problem}\label{sec:lattices}

\subsection{Uniform and graded lattices}\label{sec:geometry}

\begin{figure}
\centering
\includegraphics[width=\textwidth]{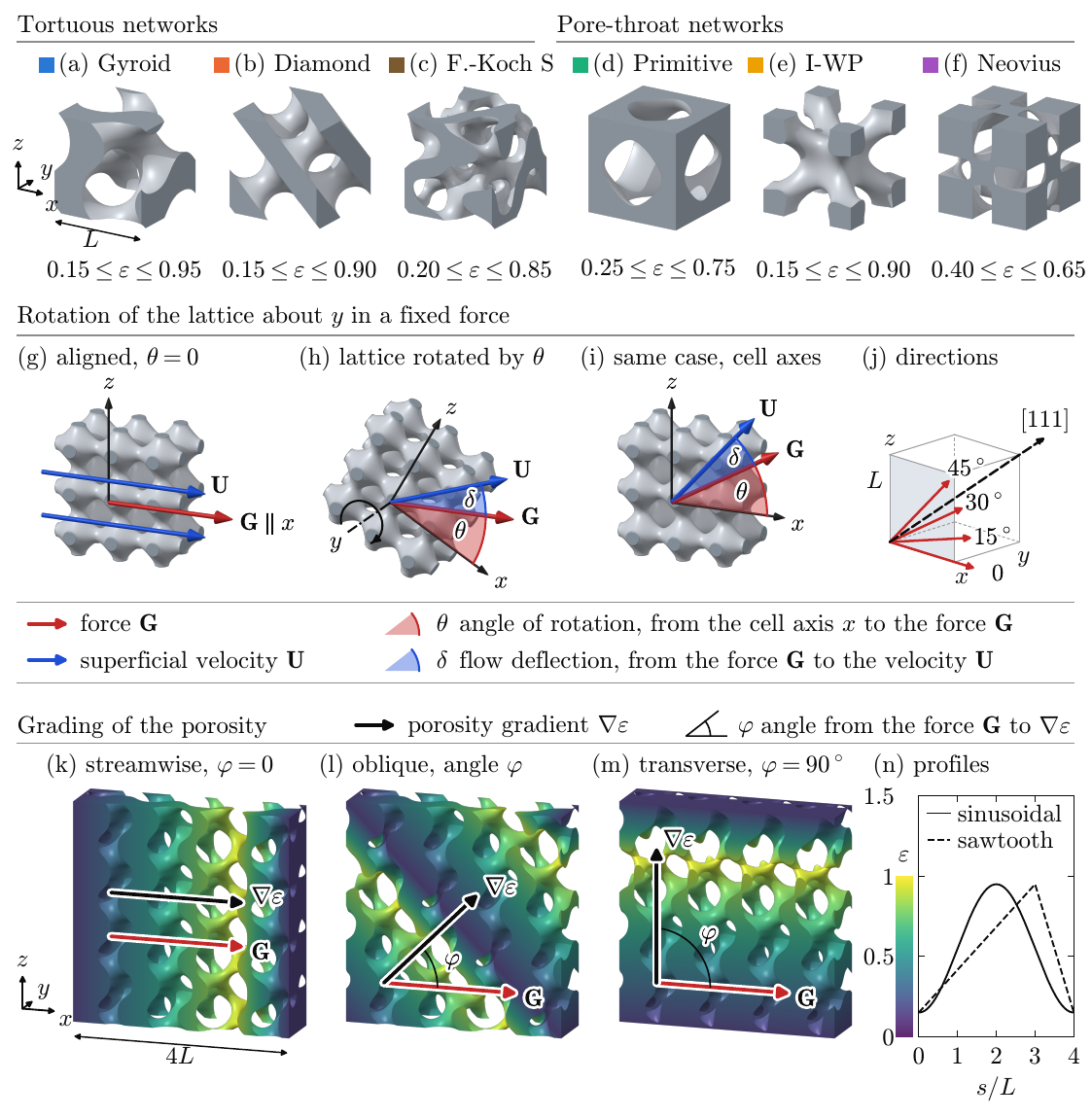}
\caption{Lattices considered and definition of the flow problem. The axes $x$, $y$ and $z$ are those of the cubic cell of edge $L$ and are the same in all figures. (a--f) One cell of each network at a porosity $\varepsilon=0.65$, with the range of porosity studied. (g--j) Rotation, shown for the Primitive of porosity 0.65 cut in the planes of its throats. (g) Aligned lattice, with the force $\boldsymbol{G}$ along the cell axis $x$ and the superficial velocity $\boldsymbol{U}$ parallel to it. (h) Lattice rotated about $y$ (dash-dotted line) by the angle $\theta$ in the same force. The velocity then deviates from the force by the deflection $\delta$, which is exaggerated for clarity. The key below the panels defines both angles, which are positive from $x$ towards $z$. (i) The case of (h) in the axes of the cell, as simulated, in which the lattice is fixed and the force is rotated by $\theta$ from $x$ towards $z$. (j) Directions of the force considered, at the stated values of $\theta$ in the $x$--$z$ plane (shaded) and along the body diagonal $[111]$. (k--m) Grading. Gyroid with a sawtooth gradient at the angle $\varphi$ to the force. The black arrow is the direction of $\nabla\varepsilon$, in which the porosity rises over the longer part of the period, and colours give the local porosity. (n) Sinusoidal and sawtooth profiles of the Gyroid over one period of four cells, with $s$ the coordinate along the gradient. The surfaces are drawn from (\ref{eq:tpms}), whereas the simulations resolve them on a grid in steps of $L/96$.}%
\label{fig:lattices}
\end{figure}

The pore space of each network is bounded by a level set of a trigonometric function $\phi(\boldsymbol{x})$ with period $L$ in $x$, $y$ and $z$. The solid occupies the region $\phi\ge c$, in which the threshold $c$ sets the porosity $\varepsilon$, and structures of this kind are termed solid-network or skeletal TPMS lattices \citep{AlKetan2019}. The functions are
\begin{equation}
\begin{aligned}
\phi_G&=\sin X\cos Y+\sin Y\cos Z+\sin Z\cos X,\\
\phi_D&=\sin X\sin Y\sin Z+\sin X\cos Y\cos Z+\cos X\sin Y\cos Z+\cos X\cos Y\sin Z,\\
\phi_S&=\cos 2X\sin Y\cos Z+\cos X\cos 2Y\sin Z+\sin X\cos Y\cos 2Z,\\
\phi_P&=\cos X+\cos Y+\cos Z,\\
\phi_I&=2(\cos X\cos Y+\cos Y\cos Z+\cos Z\cos X)-(\cos 2X+\cos 2Y+\cos 2Z),\\
\phi_V&=3(\cos X+\cos Y+\cos Z)+4\cos X\cos Y\cos Z,
\end{aligned}
\label{eq:tpms}
\end{equation}
with $X=2\pi x/L$ and likewise for $Y$ and $Z$, for the Gyroid ($G$), Diamond ($D$), Fischer--Koch~S ($S$), Primitive ($P$), I-WP ($I$) and Neovius ($V$). All lattices considered here are assembled from these cells, which form two groups (figure~\ref{fig:lattices}a--f). In the first three, referred to as tortuous networks, the pore channels change direction within every cell. In the last three, referred to as pore--throat networks, wide pores (chambers) are connected by narrow throats, through which the fluid passes as jets.

The porosity of each network is bounded from below by the closure of the throats and from above by the separation of the struts. The limits adopted here keep both phases connected in all three directions, with pores at least $0.09L$ and struts at least $0.05L$ wide at their narrowest points. The resulting ranges are 0.15--0.95 for the Gyroid, 0.15--0.90 for the Diamond and I-WP, 0.20--0.85 for the Fischer--Koch~S, 0.25--0.75 for the Primitive and 0.40--0.65 for the Neovius (figure~\ref{fig:lattices}a--f). With the exception of the I-WP, the pore--throat networks therefore admit a much narrower range than the tortuous ones.

A functionally graded lattice \citep{AlKetan2019}, hereafter graded lattice, has a porosity $\varepsilon(s)$ that varies with a coordinate $s$ over a period of $P$ cells. The threshold is adjusted at each point such that the uniform lattice with the same threshold has the porosity $\varepsilon(s)$. Two profiles are used (figure~\ref{fig:lattices}n). The sinusoidal profile is $\varepsilon=\bar\varepsilon-\Delta\varepsilon\cos(2\pi s/PL)$ with the amplitude $\Delta\varepsilon$, whereas the asymmetric sawtooth profile, hereafter sawtooth, rises linearly over three quarters of the period and falls over the last quarter. The coordinate $s$ points in the direction in which the porosity rises over the longer part, and it makes an angle $\varphi$ with the applied force (figure~\ref{fig:lattices}k--m). The gradient is termed streamwise at $\varphi=0$, transverse at $90^\circ$ and oblique in between. It is positive when the porosity rises in the direction of the force over the longer part of the period and negative when it falls, so that reversing the force changes its sign.

Two families of graded lattices are used, of which the first spans the full porosity range of each network, or half of it, over about four cells at all angles $\varphi$. In this family the gradient period $P$ is also varied at a fixed change of porosity, to 2, 8, 16 and 32 cells for the streamwise sawtooth gradient and between 1.8 and 7.1 cells at $\varphi=45^\circ$. The second family has a gradient of amplitude 0.10, with $\bar\varepsilon=0.60$ and $\Delta\varepsilon=0.10$ (0.575 and 0.075 for the Neovius), and extends to a higher Reynolds number. The rotated lattices are uniform and have a porosity of 0.65 as well as the minimum, an intermediate and the maximum porosity of each network.

\subsection{Flow problem}\label{sec:flow}

An incompressible fluid of kinematic viscosity $\nu$ is driven through the periodic pore space by a uniform force per unit mass $\boldsymbol{G}$, which represents the mean pressure gradient. The flow satisfies the Navier--Stokes equations with no slip at the walls. The superficial velocity $\boldsymbol{U}$ is the velocity averaged over time and over the total volume, with zero velocity assigned to the solid. With $U=|\boldsymbol{U}|$ and $G=|\boldsymbol{G}|$, the flow rate and the drag are expressed by
\begin{equation}
Re=\frac{UL}{\nu},\qquad f=\frac{GL}{U^2}.
\label{eq:Re}
\end{equation}
For creeping flow $f=L^2/(K\,Re)$, where $K$ is the permeability along the flow. The drag relative to its creeping-flow value is
\begin{equation}
R=\frac{GK}{\nu U}=1+F\,Re\,\frac{\sqrt{K}}{L},
\label{eq:R}
\end{equation}
in which a constant $F$ corresponds to Forchheimer's law.

The flow regimes follow the terminology of \citet{SkjetneAuriault1999}, in which $R=1$ denotes creeping flow. In the weak-inertia regime the excess drag $R-1$ grows as $Re^2$, which corresponds to the cubic law, and in the strong-inertia or Forchheimer regime $F$ is constant. Inertial flow can in addition be steady or unsteady. The flow is steady in every simulation at $Re=30$ and in some of the lattices at $Re=100$, but unsteady in all except two of the runs at $Re=300$ and in all runs at $Re=1000$.

In an unbounded medium, rotating the lattice about $y$ in a fixed force (figure~\ref{fig:lattices}h) is equivalent to rotating the force by the same angle in the opposite sense (figure~\ref{fig:lattices}i). The box is therefore kept aligned with the cells and the force is rotated. The force makes an angle $\theta$ with $x$ towards $z$, or points along the body diagonal $[111]$ (figure~\ref{fig:lattices}j), and the flow is termed aligned at $\theta=0$ and oblique at any other angle. The angle between $\boldsymbol{U}$ and $\boldsymbol{G}$ is referred to as the flow deflection. It is decomposed into the angle $\delta$ in the $x$--$z$ plane, positive from $x$ towards $z$ (figure~\ref{fig:lattices}h,i), and the angle $\delta_y$ between $\boldsymbol{U}$ and this plane.

Three directions are thus distinguished, namely those of the applied force $\boldsymbol{G}$, of the mean velocity $\boldsymbol{U}$ and of the porosity gradient $\nabla\varepsilon$. The angles $\theta$ and $\varphi$ of the lattice and of the gradient are both measured from the force, because the force is prescribed whereas the mean velocity is a result. The terms aligned, streamwise and transverse likewise refer to the force. The mean velocity is parallel to the applied force in creeping flow through uniform cubic lattices and, by symmetry, when the force acts along a cell axis. At finite inertia or in graded lattices the two directions can differ, by more than $40^\circ$ for some oblique gradients.

A graded lattice acts in series when the flow crosses the layers of equal porosity ($\varphi=0$) and in parallel when the flow runs along them ($\varphi=90^\circ$). An overbar $\overline{(\cdot)}$ denotes the average over time and over the two directions normal to $s$, including the solid. The momentum fluxes carried by the time-dependent motion, whose kinetic energy is $k$, and by the steady pore-scale motion are $\overline{u'w'}$ and $\overline{\tilde{u}\tilde{w}}$, respectively. A tilde denotes the departure of the time mean from its plane average.

\subsection{Simulations}\label{sec:method}

The Navier--Stokes equations are solved with a D3Q19 lattice-Boltzmann method with two relaxation times, $\Lambda=3/16$ \citep{Ginzburg2008}, and halfway bounce-back at voxel walls. The figures show the design surface, which the voxels approximate in steps of $L/N$. Each cell is resolved by $N=96$ nodes per $L$, and by 144 in the rotated Diamond and I-WP of minimum porosity at $Re=100$, and the computational domains contain 8 to 100 cells with up to 88 million nodes.

Simulations at $Re\le300$ were generally performed without a subgrid-scale model. However, \nresc\ of the 552 cases at $Re=100$ and 300, nearly all of them lattices that contain low-porosity layers, required additional subgrid-scale dissipation to maintain numerical stability. At $Re=1000$, large-eddy simulations were performed using the Smagorinsky model \citep{Smagorinsky1963} with a coefficient of 0.1, increased to 0.2 in twelve cases (\S\,S3 of the supplementary material).

The influence of this closure was assessed from the mean eddy viscosity and from repeated simulations. At $Re=1000$ the median ratio of the spatially averaged eddy viscosity to the molecular viscosity is approximately \lesmed\,\%. The spatially averaged viscosity ratio alone does not determine the contribution of the model to the total dissipation, owing to the spatial correlation between the eddy viscosity and the strain rate. In the uniform lattices of porosity 0.65 at this $Re$ the ratio is 6 to 12\,\%, whereas the model accounts for 14 to 20\,\% of the dissipation in all six networks (\S\,S3). In the \nresc\ stabilised cases at lower $Re$ the median ratio of the mean viscosities is 4\,\%, and it remains below 10\,\% in four fifths of them. It exceeds 0.5 in eleven cases at $Re=300$, all of them uniform Diamond, Primitive and I-WP lattices of minimum porosity, with a maximum of \rescmax. Increasing the coefficient from 0 to 0.1 changes the drag of a graded Fischer--Koch~S by 3\,\% at $Re=100$, whereas an increase from 0.1 to 0.2 changes that of a graded Neovius by about 18\,\% at $Re=300$. The two signs of a gradient are therefore always compared at the same coefficient. In the Primitive of minimum porosity at $Re=300$, a finer grid with the smaller coefficient lowers the drag at $\theta=45^\circ$ by about 20\,\%. Its values at this $Re$ are estimates, and the directions of the force are not compared at $Re=300$ in these three lattices of minimum porosity.

The sensitivity to the grid resolution and the computational-domain size was examined in the same manner. Refinement from 96 to 144 nodes per $L$ changes the drag by at most 5\,\% up to $Re=100$ and by at most 8\,\% in the graded lattices at $Re=300$, with two exceptions. In the rotated Diamond, I-WP and Primitive of minimum porosity the coarser grid underestimates the drag at $Re=100$ by up to 15\,\%, so that the finer grid is used for the first two. In the Primitive graded over its full range the change reaches 11\,\% at $Re=30$, which is small compared with the effect discussed in \S\,\ref{sec:graded}. Along the axis of the Primitive and the I-WP the jets at $Re=300$ become unsteady only when the box contains several cells. For these two networks the combined sensitivity to the grid and the domain size indicates an uncertainty of about 5\,\% in the drag. The uncertainty due to the grid and the model is about 7\,\% at $Re=1000$, and the principal trends associated with lattice rotation and porosity grading exceed these uncertainties. Smaller differences, in particular those between the two signs of a gradient, are interpreted only where paired simulations on the same grid support them (\S\,\ref{sec:sense-sense}).

The magnitude of the force is adjusted during the initial transient until the target Reynolds number is reached and is then held constant. Averages are taken over at least 15 flow-through times $L/U$ of one cell, or until the flow is steady, except in twelve runs of the Primitive over its full range of porosity at $Re=100$, which cover only 8. The runs of each lattice proceed from low to high $Re$, each initialised with the final flow of the preceding one, except for the repeated runs, which start from rest. In unsteady flow the Reynolds number attained under the constant force can differ from its target. The drag is then plotted at the attained value, and ratios between two lattices are formed after interpolation to the same $Re$. The peak velocity remains below 0.15 of the lattice sound speed in \machq\,\% of the runs, and the remainder are discussed in the supplementary material. Every drag value is normalised with the creeping-flow permeability of its own voxel geometry, computed with the same code.

The simulations comprise \nlat\ combinations of lattice and direction and \nrun\ runs in total (table~\ref{tab:cases}). One set is computed at up to five Reynolds numbers between 10 and 1000, and a second set of single cells at $Re$ between 1 and 16 covers the weak-inertia limit. The supplementary material lists the number of runs by group, network and Reynolds number (figure~S1), the geometry, drag and mean flow of each, and the full set of numerical checks (\S\,S3).

\begin{table}
\centering
\resizebox{\textwidth}{!}{\begin{tabular}{llllrr}
\toprule
Group & Direction & Porosity & $Re$ & Box & $n$\\
\midrule
Rotated, uniform & 0, 15, 30, $45^\circ$, $[111]$ & 0.65 & 10--1000 & 27--64 & 31\\
Rotated, uniform & 0, 30, $45^\circ$, $[111]$ & minimum, intermediate, maximum & 10--1000 & 8--27 & 68\\
Rotated, weak inertia & 0, 15, 30, $45^\circ$, $[111]$ & eight values & 1--16 & 1--4 & 223\\
Sinusoidal gradient & $\varphi=0$, $90^\circ$ & amplitude 0.10, half and full range & 10--1000 & 16--32 & 54\\
Sawtooth gradient, streamwise & $\varphi=0$, $\pm$ & amplitude 0.10 & 10--1000 & 16 & 12\\
Sawtooth gradient, oblique & $\varphi=0$--$90^\circ$, $\pm$ & full range & 1--300 & 16--64 & 76\\
Sawtooth gradient, period & $\varphi=0$, $45^\circ$ & full range & 10--300 & 4--100 & 54\\
\bottomrule
\end{tabular}}
\caption{Lattices simulated. All are solid-network TPMS lattices. Rotated lattices are uniform. A streamwise gradient has $\varphi=0$, a transverse one $\varphi=90^\circ$, and $\pm$ marks a positive and a negative gradient. Families are denoted $G$, $D$, $S$, $P$, $I$ and $V$ as in (\ref{eq:tpms}), $n$ is the number of lattices and directions of each group and box the size of the domain in cells.}
\label{tab:cases}
\end{table}
\section{Predictions from symmetry and local equilibrium}\label{sec:theory}

\subsection{Weak inertia and the drag--deflection rule}\label{sec:theory-turn}

In a cubic lattice the creeping-flow drag is independent of direction, whereas for weak inertia the force can be expanded in powers of the velocity \citep{MeiAuriault1991,SkjetneAuriault1999,Balhoff2010}. With $\boldsymbol{n}=\boldsymbol{U}/U$,
\begin{equation}
\frac{K}{\nu U}\,\boldsymbol{G}=\boldsymbol{n}+Re\,\boldsymbol{b}(\boldsymbol{n})+Re^2\,\boldsymbol{c}(\boldsymbol{n})+Re^3\,\boldsymbol{d}(\boldsymbol{n})+\dots,
\label{eq:expansion}
\end{equation}
where the components of $\boldsymbol{b}$, $\boldsymbol{c}$ and $\boldsymbol{d}$ are polynomials of degree 2, 3 and 4 in those of $\boldsymbol{n}$. The point group of the lattice restricts these polynomials. Among the solids considered here, the Diamond, Primitive, I-WP and Neovius have full cubic symmetry ($m\bar{3}m$), the Gyroid is chiral ($432$) and the Fischer--Koch~S has tetrahedral symmetry ($\bar{4}3m$).

The work done by the force determines the lowest orders without reference to symmetry. In steady flow convection does no net work, so that $\boldsymbol{G}\cdot\boldsymbol{U}=\nu\langle|\nabla\boldsymbol{u}|^2\rangle$, where the brackets denote the mean over the cell. The velocity is expanded as $\boldsymbol{u}=\boldsymbol{u}_0+\boldsymbol{u}_1+\boldsymbol{u}_2+\dots$ at fixed $\boldsymbol{U}$, where $\boldsymbol{u}_0$ is the Stokes flow and $\boldsymbol{u}_m$ is of degree $m+1$ in $\boldsymbol{U}$. The corrections have no mean flow, and every product of $\nabla\boldsymbol{u}_0$ with a correction therefore averages to zero. Hence
\begin{equation}
\boldsymbol{G}\cdot\boldsymbol{U}=\nu\left\langle|\nabla\boldsymbol{u}_0|^2\right\rangle+\nu\left\langle|\nabla\boldsymbol{u}_1|^2\right\rangle+2\nu\left\langle\nabla\boldsymbol{u}_1:\nabla\boldsymbol{u}_2\right\rangle+\dots ,
\label{eq:work}
\end{equation}
where the terms are of degree 2, 4 and 5 in $U$. Three results follow for the drag of any periodic medium. There is no correction of order $Re$, the first correction, of order $Re^2$, is positive in every direction, and only the next one, of order $Re^3$, changes sign with the flow.

The first two of these results are known, since \citet{MeiAuriault1991} showed by homogenisation that the quadratic term has no component along the flow but may have one across it. They also found that the cubic term raises the drag of an isotropic medium. \citet{SkjetneAuriault1999} obtained the sign of the cubic term for any matrix and concluded, in addition, that the quadratic term vanishes altogether, a conclusion that is not general (\S\,S7 of the supplementary material). By (\ref{eq:work}) the quadratic term does no work and must therefore be perpendicular to the velocity, in which case it deflects the flow without contributing to the drag.

In a uniform cubic lattice the quadratic term $\boldsymbol{b}$ is absent, because the first two groups exclude it directly. The third admits only the form $b_i\propto n_jn_k$, with $i$, $j$ and $k$ all different, which would give a drag proportional to $n_xn_yn_z$ and is therefore excluded by (\ref{eq:work}). The first correction is then the cubic one, which has two constants for all three groups,
\begin{equation}
c_i=\alpha\,n_i+\beta\,n_i^3 .
\label{eq:cubic}
\end{equation}
Its component along the flow gives the drag,
\begin{equation}
R-1=Re^2\left(\alpha+\beta\sum_i n_i^4\right),\qquad \sum_i n_i^4=1-\tfrac{1}{2}\sin^2 2\theta\ \ (x\text{--}z\text{ plane}),\quad \tfrac{1}{3}\ \ ([111]),
\label{eq:dragdir}
\end{equation}
so that the drag in any direction follows from the drag at 0 and $45^\circ$,
\begin{equation}
R(\theta)=R_0+(R_{45}-R_0)\sin^2 2\theta,\qquad R_{111}=R_0+\tfrac{4}{3}(R_{45}-R_0).
\label{eq:harmonic}
\end{equation}
The component normal to the flow must be balanced by a transverse Darcy force, which deflects the flow from the applied force by
\begin{equation}
\delta=-\tfrac{1}{2}\,(R_{45}-R_0)\sin 4\theta .
\label{eq:deflection}
\end{equation}
The deflection introduces no additional constant. In these relations $\theta$ is strictly the angle of the mean velocity. Because the deflection is itself of order $Re^2$, replacing it by the angle of the force, as in the simulations, alters the drag only at order $Re^4$. Equations (\ref{eq:harmonic}) and (\ref{eq:deflection}) are referred to together as the drag--deflection rule. Drag measurements along two independent directions, that is, directions with different values of $\sum_i n_i^4$, are sufficient to determine both the drag and the flow deflection in arbitrary directions at this order. For a square array of cylinders the expansion of \citet{To2016} contains the same rule, since its components along and across the force share one coefficient, although the deflection was not related to the drag.

At this order the deflection remains in the $x$--$z$ plane. This in-plane component is directed towards lower drag and vanishes along the symmetry directions $\theta=0$ and $45^\circ$. It equals $-\frac14\,\mathrm{d}R/\mathrm{d}\theta$, because the cubic force is the gradient of a potential of fourth degree in the velocity. Such potentials are known for non-Newtonian creeping flow \citep{Orgeas2007} and have been proposed for non-Darcy flow \citep{RussoSpena2001}, whereas in a cubic lattice the existence of the potential is not an assumption, because symmetry admits no other cubic term. A lower symmetry provides no such guarantee, and in the elliptic cylinders of \citet{KimLee2001} two constants that a potential would make equal differ by up to a third. A Darcy--Forchheimer law with a constant tensor contains neither the directional dependence of the drag nor the deflection, since a second-rank tensor that respects cubic symmetry is isotropic. The direction-dependent tensor introduced by \citet{Aghaei2024} is therefore a requirement of symmetry rather than a refinement. Both constants can also be obtained from two linear problems of creeping flow, without a simulation of inertial flow (\S\,S8 of the supplementary material).

An out-of-plane component $\delta_y$ can appear at the next order. The term of fourth degree contributes no drag for a force in the $x$--$z$ plane, but it can deflect the flow out of that plane unless the lattice has full cubic symmetry. For the chiral group its $y$ component is $d_y\propto n_xn_z(n_z^2-n_x^2)$, and for the tetrahedral group $d_y\propto n_xn_z$, so that
\begin{equation}
\delta_y\propto Re^3\sin4\theta\ \ (\text{Gyroid}),\qquad \delta_y\propto Re^3\sin2\theta\ \ (\text{Fischer--Koch S}),\qquad \delta_y=0\ \ (\text{others}).
\label{eq:outofplane}
\end{equation}
A force along the diagonal of a cell face, for which the in-plane deflection vanishes, is therefore predicted to drive an out-of-plane flow in the Fischer--Koch~S but in none of the other five networks. \citet{Lakes2026} proposed a transverse flow in chiral solids that is linear in the velocity and requires a spatially varying flow, whereas the effect derived here is inertial and exists in a uniform flow.

\subsection{Local equilibrium in graded lattices}\label{sec:theory-local}

Let $G_u(\varepsilon,U)$ be the drag law of the uniform lattice. The layered-medium model assumes local equilibrium, that is, each layer of a graded lattice behaves as the uniform lattice of the same porosity. Continuity then requires the velocity $U_s$ across the layers to be the same in all of them, and the periodicity of the pressure along the layers requires the same of the tangential force $G_t$,
\begin{equation}
U_s(s)=\mathrm{const},\qquad G_t(s)=\mathrm{const},\qquad \boldsymbol{G}(s)=G_u\left(\varepsilon(s),U(s)\right)\frac{\boldsymbol{U}(s)}{U(s)}.
\label{eq:local}
\end{equation}
The means of $\boldsymbol{U}(s)$ and $\boldsymbol{G}(s)$ over a period are the superficial velocity and the applied force. For a streamwise gradient the forces are averaged at a common velocity, whereas for a transverse gradient the velocities are averaged under a common force,
\begin{equation}
G_\ell=\overline{G_u(\varepsilon,U)}\ \ (\varphi=0),\qquad \overline{U(s)}=U\ \text{with}\ G_u\left(\varepsilon(s),U(s)\right)=G_\ell\ \ (\varphi=90^\circ),
\label{eq:series}
\end{equation}
where the overbar is the mean over a period and the subscript $\ell$ denotes the layered-medium model. The model contains no adjustable constant once the uniform lattice is known, and the underlying data are listed in the supplementary material (tables~S4 and S5). It neglects the kinetic-energy carry-over from one layer to the next and any momentum exchange between layers. For both signs of the gradient it gives the same result, since (\ref{eq:local}) is unchanged when the profile is reversed.

For creeping flow the graded lattice has the permeabilities $K_s=(\,\overline{K^{-1}}\,)^{-1}$ across the layers and $K_t=\overline{K}\ge K_s$ along them. Under an oblique force the flow is therefore deflected towards the layers by
\begin{equation}
\tan\delta=-\frac{(r-1)\sin\varphi\cos\varphi}{\cos^2\varphi+r\sin^2\varphi},\qquad r=\frac{K_t}{K_s},\qquad |\delta|_{\max}=\arcsin\frac{r-1}{r+1}\ \ \text{at}\ \tan\varphi=r^{-1/2}.
\label{eq:steer}
\end{equation}
The deflection depends on the contrast $r$ alone. The angle of maximum deflection lies below $45^\circ$ and shifts towards the direction of the gradient as the contrast increases. If the walls of a duct confine the flow to a prescribed direction, the same balance appears as a force normal to the flow, a lift, whose ratio to the drag is $\tan|\delta|$.

Inertia changes this contrast. When it dominates in every layer, the drag of a layer grows as $U^2$, and the contrast in (\ref{eq:local}) is set by $G_u/U^2$ instead of $1/K$. Since this drag coefficient varies less with porosity than the inverse permeability, the layered-medium model predicts that the deflection decreases as the Reynolds number increases.

\subsection{Sign of the gradient}\label{sec:theory-reverse}

In creeping flow the drag and the deflection are independent of the sign of the gradient, whatever the profile, and the work balance (\ref{eq:work}) also holds for a graded lattice. For a streamwise gradient the symmetry of the lattice keeps the flow parallel to the force, and the drag can therefore depend on the sign only from the order $Re^3$. An oblique gradient, in contrast, admits the quadratic term, so that the sign enters at first order in $Re$. The effect is measured by the diodicity $Do=f_-/f_+$, the ratio of the drag of the negative gradient to that of the positive one at the same $Re$ \citep{Vezies2026}. The derivation and the test of these orders are given in the supplementary material (\S\,S7).

\subsection{Gradient period}\label{sec:theory-length}

The layered-medium model is the limit of a gradient period that is long compared with the cell. Consider a porosity that changes over a period of $P$ cells with a fixed shape, $\varepsilon=\varepsilon(\xi)$ with $\xi=s/(PL)$, so that a longer period stretches the whole profile. The layers then deviate from local equilibrium by terms in the derivatives of the porosity,
\begin{equation}
G(s)=G_u+\frac{a_1}{P}\,\varepsilon'+\frac{1}{P^2}\left(a_2\,\varepsilon''+a_3\,\varepsilon'^2\right)+\frac{1}{P^3}\left(a_4\,\varepsilon'''+a_5\,\varepsilon'\varepsilon''+a_6\,\varepsilon'^3\right)+\dots ,
\label{eq:gradexp}
\end{equation}
where the coefficients $a_i$ depend on the local porosity and on the velocity, and the prime denotes the derivative with respect to $\xi$. The first correction can be large within a layer, but its mean over a period vanishes, because a function of $\varepsilon$ multiplied by $\varepsilon'$ is the derivative of another function of $\varepsilon$. The second-order terms leave a contribution in $\overline{\varepsilon'^2}$, which is the same for both signs, and the third-order terms leave one in $\overline{\varepsilon'^3}$, which changes sign with the gradient. Therefore
\begin{equation}
\frac{G}{G_\ell}-1\propto P^{-2},\qquad Do-1\propto P^{-3},
\label{eq:length}
\end{equation}
provided that the kinetic-energy carry-over ends well within one period, a condition quantified by the carry-over length of \S\,\ref{sec:turned-finite}. The drag of a graded lattice is thus predicted to approach the layered-medium model as $P^{-2}$, and its dependence on the sign of the gradient to vanish faster still.

Homogenisation of creeping flow leads to an equivalent result. In a macroscopically uniform medium the first corrector to Darcy's law cancels and the second is a Brinkman term, whereas a spatially varying permeability retains the first \citep{Auriault2005}. In a periodic profile this corrector acts in each layer and cancels only in the mean over the period, so that a lattice intended to act as a diode must be graded over a few cells.
\section{Rotated lattices}\label{sec:turned}

\subsection{Uniform lattices and published laws}\label{sec:turned-laws}

\begin{figure}
\centering
\includegraphics[width=\textwidth]{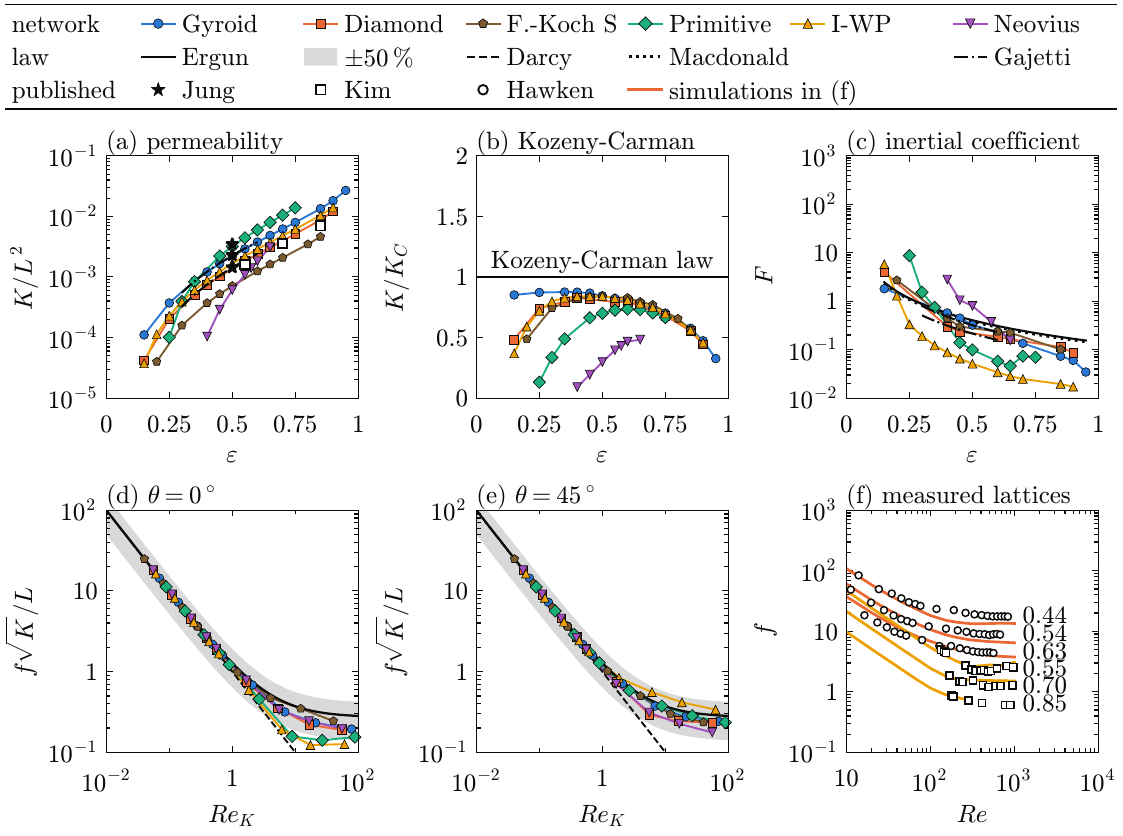}
\caption{Uniform lattices compared with published laws. (a) Permeability, with the fits of \citet{Gajetti2025} for the Gyroid and the Diamond and the values of \citet{JungTorquato2005} for these two and the Primitive. Squares are the I-WP lattices measured by \citet{Kim2026}. (b) Permeability divided by that of \citet{Carman1937}, $K_C=\varepsilon^3/(5S^2)$, with $S$ the wetted surface per unit volume. (c) Coefficient $F$ of (\ref{eq:R}) at $Re=100$ along a cell axis, with the laws of \citet{Ergun1952} and \citet{Macdonald1979} for packed beds and the fits of \citet{Gajetti2025}. (d,e) Friction factor of the lattices of porosity 0.65 against $Re_K=Re\sqrt{K}/L$ for two directions of the force. The laws are those of Darcy, $1/Re_K$, and Ergun, $1/Re_K+F_E$. The shaded band is $\pm50\,\%$ of Ergun's law, the accuracy that \citet{Macdonald1979} found for a law of this form in packed beds. (f) Friction factor of the Diamond and the I-WP along the axis, with the porosity at the end of each curve. Lines are the simulations, interpolated between simulated porosities except for the I-WP at 0.70 and 0.85. Circles are the Diamond of \citet{Hawken2023} and squares the I-WP of \citet{Kim2026}, each read from their figure 10. The printed samples were confined in a pipe, two to three cells wide for the Diamond and less than two for the I-WP, whereas the simulated lattice is periodic.}
\label{fig:laws}
\end{figure}

The uniform, aligned lattices are first compared with published laws, which then serve as a reference for the rotated and graded ones (figure~\ref{fig:laws}). The permeability agrees with published values (figure~\ref{fig:laws}a), since it lies within 3\,\% of the Gyroid fit and within 4\,\% of the Diamond fit of \citet{Gajetti2025} over their porosity range. The values of \citet{JungTorquato2005} at a porosity of 0.5 are reproduced within about 8\,\%, with the largest difference in the Primitive. The measured permeability of the body-centred cubic lattices of \citet{Kim2026}, which are I-WP networks like the present ones, is 25 to 33\,\% lower. Their samples were less than two cells wide and confined in a pipe, and some inertia remained at the lowest speeds.

The equation of \citet{Carman1937}, in which the pore size is based on the wetted surface, reproduces the trend at medium porosity (figure~\ref{fig:laws}b). It exceeds the simulations there by 14 to 35\,\% in the tortuous networks and the I-WP, overestimates the permeability at every porosity and fails at both ends of the range. Near the lower limit the resistance of the Primitive and the Neovius is concentrated in throats that represent a small part of the surface, and the equation is up to ten times too high. Near the upper limit the solid becomes a frame of thin struts, for which a bundle of channels is no longer an appropriate model.

The coefficient $F$ distinguishes the two groups of networks (figure~\ref{fig:laws}c). For packed beds \citet{Ergun1952} and \citet{Macdonald1979} have $F\propto\varepsilon^{-3/2}$, and Ergun's law expressed with the permeability has the coefficient $F_E=1.75/\sqrt{150}\,\varepsilon^{-3/2}$, which requires no particle size. The tortuous networks follow this trend at medium porosity and fall below it at higher porosity, and between porosities of 0.4 and 0.6 the Gyroid and the Diamond lie within 20\,\% of the fits of \citet{Gajetti2025}. In the pore--throat networks, by contrast, $F$ crosses the law, from two to eight times $F_E$ when the throats are nearly closed to only a tenth of it in the I-WP of high porosity.

This departure from the packed-bed law depends on the direction of the force. Along the axis all six lattices lie between the laws of Darcy and Ergun (figure~\ref{fig:laws}d), with the Primitive and the I-WP closest to Darcy's law. From $Re=100$ onwards the friction factors of these two networks are only 0.4 to 0.5 times that of Ergun. When the force is rotated by 30 or $45^\circ$, both approach Ergun's law and lie between 0.8 and 1.3 times its value (figure~\ref{fig:laws}e). The resistance of the lattice in these oblique directions is thus comparable to that of a packed bed of equal permeability. Ergun's law with the permeability of the lattice then provides a first estimate within 40\,\% for all six networks. Packed beds themselves show similar scatter, since \citet{Macdonald1979} could represent the published data for beds of many particle shapes only to within 50\,\% (shaded).

Two of the networks have also been measured along a cell axis (figure~\ref{fig:laws}f), among them the I-WP, for which \citet{Kim2026} report the pressure drop at three porosities up to $Re\approx1000$. The simulations, without any adjustment, differ from the experiment by 13\,\% in the median and by at most 28\,\%, and at high $Re$ most of the measured values are the lower ones. For the Diamond of \citet{Hawken2023} the difference is 18\,\% in the median and at most 36\,\%, and the measured values are the higher ones at high $Re$. The two experiments therefore reveal no common bias of the simulations, and they confirm the contrast between the two groups of networks. Although the Diamond of porosity 0.54 and the I-WP of 0.55 have nearly the same pore volume, only the I-WP contains straight open paths along the axis. At high $Re$ the measured friction factor of the Diamond is accordingly more than three times that of the I-WP, and the simulated one about two and a half times.

These comparisons support the simulations but do not constitute a strict validation, for three reasons. First, the geometries differ, because the simulated lattice is periodic and its walls follow the design surface in the small steps of the grid, whereas the samples were confined in a pipe. Those of \citet{Kim2026} were less than two cells wide, and the roughness of their printed walls is not reported. Those of \citet{Hawken2023} were two to three cells wide, and a film of resin narrowed their pores, for which reason the porosity found by tomography is used here. The influence of the confinement is not settled, since \citet{Hawken2023} observed none when the diameter of the column was changed. \citet{Pagenkopf2026}, in contrast, measured sheet Diamonds in square ducts at higher Reynolds numbers, and in a duct two cells wide the pressure gradient was almost twice their estimate for a wide lattice. Second, the measured values were read from published figures, most of the simulated curves are interpolated in porosity, and the permeabilities differ. The measurements of \citet{Kim2026} in figure~\ref{fig:laws}(f) start at $Re\approx130$ and do not test the Darcy regime, and the permeability fitted by \citet{Hawken2023} is 18 to 54\,\% higher than the present one. Third, all of these measurements were made along the axis of uniform lattices and therefore do not test the results for rotated or graded lattices. Measurements in a rotated Gyroid are considered in \S\,\ref{sec:turned-finite}. The sheet Gyroid and sheet Primitive of \citet{Kim2026} are not plotted, because a sheet separates two channels that each contain about half of the pore space and is thus a different geometry.

\subsection{Weak inertia}\label{sec:turned-weak}

\begin{figure}
\centering
\includegraphics[width=\textwidth]{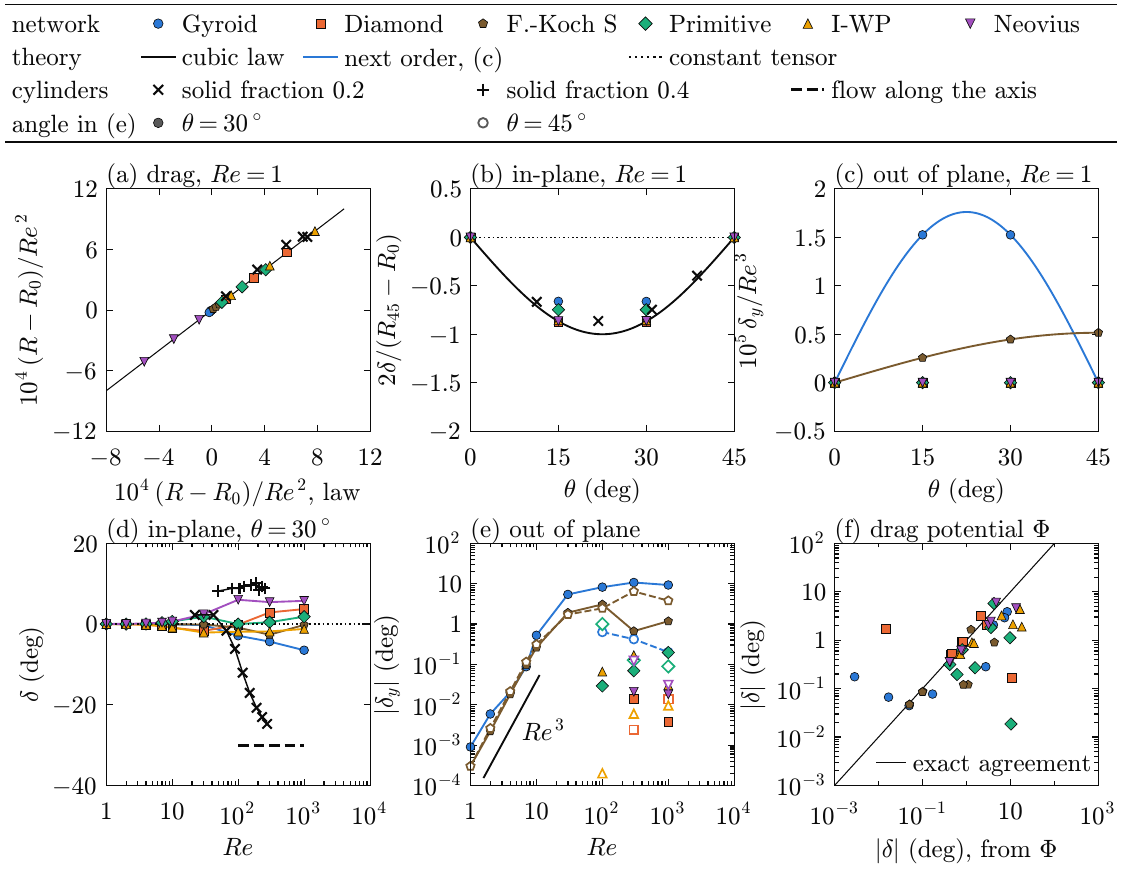}
\caption{Weak-inertia drag and flow deflection in rotated lattices of porosity 0.65. (a) Excess drag of all directions at $Re=1$ against the cubic law of weak inertia \citep{MeiAuriault1991,SkjetneAuriault1999} in the form (\ref{eq:harmonic}). (b) In-plane deflection scaled by the anisotropy of the drag. The solid line is the drag--deflection rule (\ref{eq:deflection}) and the dotted line a Darcy--Forchheimer law with a constant tensor. (c) Out-of-plane deflection, with lines proportional to $\sin4\theta$ and $\sin2\theta$ by (\ref{eq:outofplane}). (d) In-plane deflection at $\theta=30^\circ$. The dashed line corresponds to a flow that remains along the axis, as in the lanes of arrays of square bars \citep{Aghaei2024}. (e) Out-of-plane deflection at $\theta=30^\circ$ (filled, solid) and $45^\circ$ (open, dashed). Values below $10^{-4}$ degrees, which include all steady flows of the four networks without lines, are not shown. (f) Deflection at 15 and $30^\circ$ for $Re\ge7$ against the value obtained if the force were the gradient of a potential $\Phi(\boldsymbol{U})$ with the same drag. On the line both values agree exactly. Black crosses in (a,b,d) and plus signs in (d) are square arrays of circular cylinders of solid fraction 0.2 and 0.4, read from figures 6, 8, 14 and 17 of \citet{KochLadd1997}. Their $Re$ is based on the superficial velocity and the pitch, and the force in (d) is at $31^\circ$.}
\label{fig:deflection}
\end{figure}

The simulations first serve to establish whether the predictions of \S\,\ref{sec:theory-turn} remain valid over the investigated Reynolds-number range. At $Re=1$ the variation of the drag with direction follows (\ref{eq:harmonic}) in all six lattices (figure~\ref{fig:deflection}a). The drag at 0 and $45^\circ$ determines the values at 15 and $30^\circ$ and along the body diagonal, although the anisotropy of the lattices differs in sign and by an order of magnitude (supplementary material, table~S1, for all porosities). The deflection then follows without an additional constant and in the predicted direction, that of lower resistance. Divided by half the difference between the drag values at 0 and $45^\circ$, it collapses on $-\sin4\theta$ (figure~\ref{fig:deflection}b). The largest departure from this curve occurs in the Gyroid, whose anisotropy nearly vanishes at this porosity, so that the next order of inertia is already perceptible at $Re=1$.

Since the drag--deflection rule is a consequence of the cubic point group and not of the pore shape, it should also apply to other ordered media, and earlier observations are consistent with this expectation. In square arrays of square cylinders, whose plane symmetry leads to the same form, \citet{Lasseux2011} found the smallest correction along the axes and the largest along the diagonal. The mean flow was deflected towards the nearest axis, except along 0, 45 and $90^\circ$. At low Reynolds number the deflection was largest at $22.5^\circ$, where $\sin4\theta$ has its maximum. In a dense cubic array of spheres the flow is likewise deflected towards the direction of lower drag \citep{HillKochLadd2001b}. \citet{Bendali2025} showed that one fourth-order tensor describes the weak inertia of two-dimensional arrays in every direction. In a cubic lattice symmetry leaves only two constants of this tensor, which the drag values along two directions supply, so that the rule contains these observations and, in addition, predicts the magnitude of the deflection.

The square array of circular cylinders of \citet{KochLadd1997} provides an independent quantitative test, because they tabulated the drag and the deflection as two separate coefficients. The drag alone reproduces their deflection within about 15\,\% at a solid fraction of 0.2 (crosses). In a denser array, of solid fraction 0.4, they found a weak deflection of the opposite sign. The drag of that array hardly depends on direction at weak inertia, so that the cubic term produces little deflection and the next order of inertia becomes important early. Further arrays compared in the supplementary material, together with two-dimensional simulations, support this interpretation. In practice, the rule allows the deflection to be inferred from drag measurements along two directions without a transverse sensor, whereas a Darcy--Forchheimer law with a constant tensor predicts no deflection (dotted line).

An out-of-plane mean flow is found in two lattices only, as predicted by (\ref{eq:outofplane}). It varies as $\sin4\theta$ in the chiral Gyroid and as $\sin2\theta$ in the Fischer--Koch~S, where it is largest along the face diagonal, the direction in which the in-plane deflection vanishes (figure~\ref{fig:deflection}c). In the other four networks it remains at the level of round-off as long as the flow is steady. When the flow is unsteady, a mean value of at most $1^\circ$ remains, which may result from the finite averaging time or from states that break the symmetry. In the Gyroid and the Fischer--Koch~S the amplitude grows as $Re^3$ up to $Re\approx7$ (figure~\ref{fig:deflection}e), in agreement with (\ref{eq:outofplane}). At $Re=100$ it exceeds the in-plane deflection of the Gyroid, but chirality is a weak source of swirl or lift at low Reynolds number and not at moderate Reynolds number.

\subsection{Finite Reynolds number}\label{sec:turned-finite}

\begin{figure}
\centering
\includegraphics[width=\textwidth]{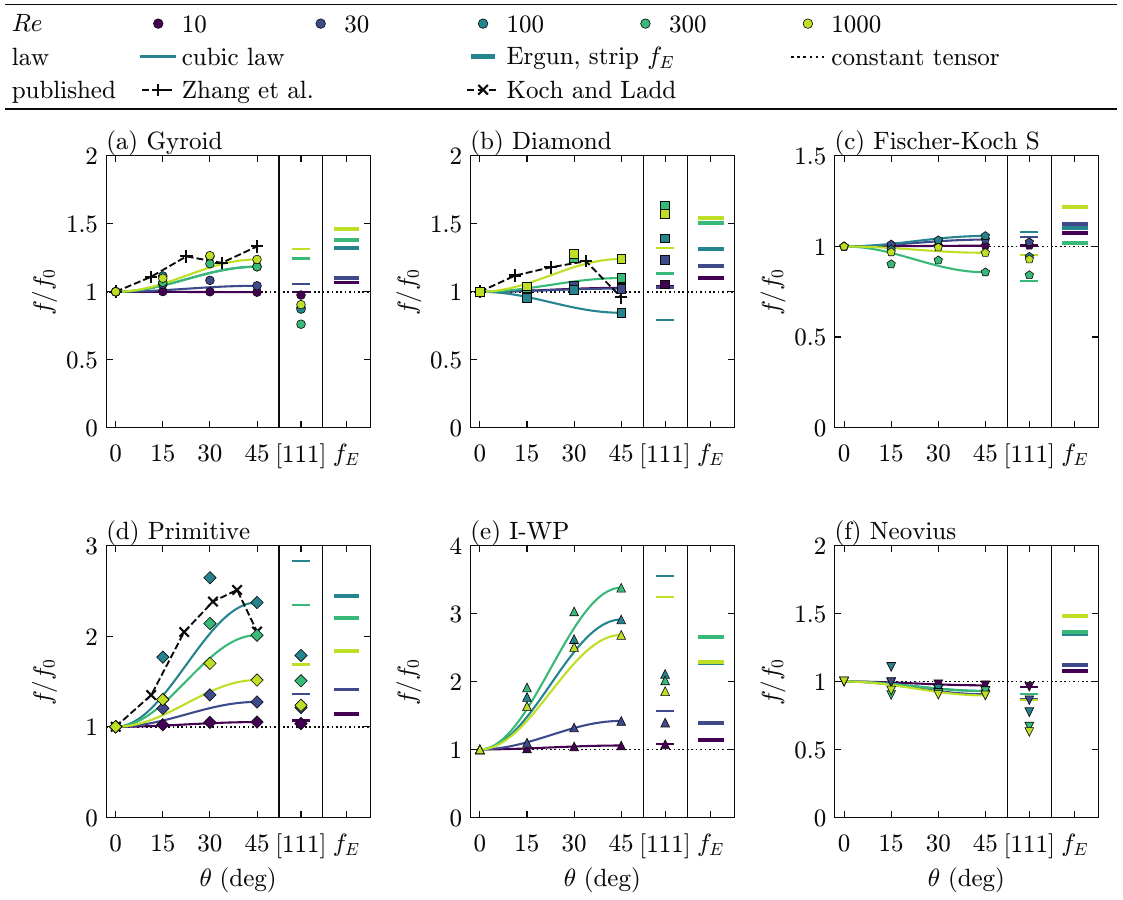}
\caption{Drag of rotated lattices of porosity 0.65 divided by the drag $f_0$ along a cell axis, against the angle $\theta$ of the force in the $x$--$z$ plane and along the body diagonal. Colours give $Re$. Lines and horizontal bars show the drag--deflection rule (\ref{eq:harmonic}), determined by the values at 0 and $45^\circ$. The dotted line is a Darcy--Forchheimer law with a constant tensor, and dashed lines only connect published values. The bars in the strip $f_E$ give the drag by the equation of \citet{Ergun1952} with the permeability of the lattice, which is independent of direction. The plus signs in (a,b) are lattices of porosity 0.90 between plates one cell apart in turbulent flow, read from figure 17 of \citet{ZhangT2023}. The crosses in (d) are a square array of circular cylinders of solid fraction 0.2 at $Re\approx100$ \citep{KochLadd1997}. The vertical scales differ between panels.}
\label{fig:rotation}
\end{figure}

The weak-inertia approximation loses accuracy as higher-order inertial contributions become significant. Beyond $Re\approx10$ the drag remains dependent on direction but is no longer described by a single harmonic (figure~\ref{fig:rotation}). \citet{Firdaouss2000} observed a departure from the cubic law at the same cell Reynolds number in two-dimensional ordered media. In a square array of cylinders \citet{Cancilla2025} found the lowest permeability near $15^\circ$ at $Re\approx30$ and at a still smaller angle at higher $Re$, whereas a single harmonic would place it at 0 or $45^\circ$.

The largest effect of direction occurs in the Primitive and the I-WP, whose throats are aligned along the cell axes. At $Re=100$ and a porosity of 0.65 the drag of the Primitive at $30^\circ$ is 2.6 times that along the axis, and the drag of the I-WP at $45^\circ$ is 2.9 times as high. Similar factors have been reported for other conditions, among them a factor of more than two in the strut lattices of \citet{Roper2013}, with little change between $22.5$ and $45^\circ$. In the turbulent flow of \citet{LiXiaolong2026} the pressure drop at $45^\circ$ was twice that along the axis in the I-WP and 1.6 times in the Primitive. Most of the change occurs within the first few degrees. At $15^\circ$ the drag of both networks is already 1.8 times that at $0^\circ$, whereas relation (\ref{eq:harmonic}) with the drag at 0 and $45^\circ$ would give only 1.3 and 1.5.

\begin{figure}
\centering
\includegraphics[width=\textwidth]{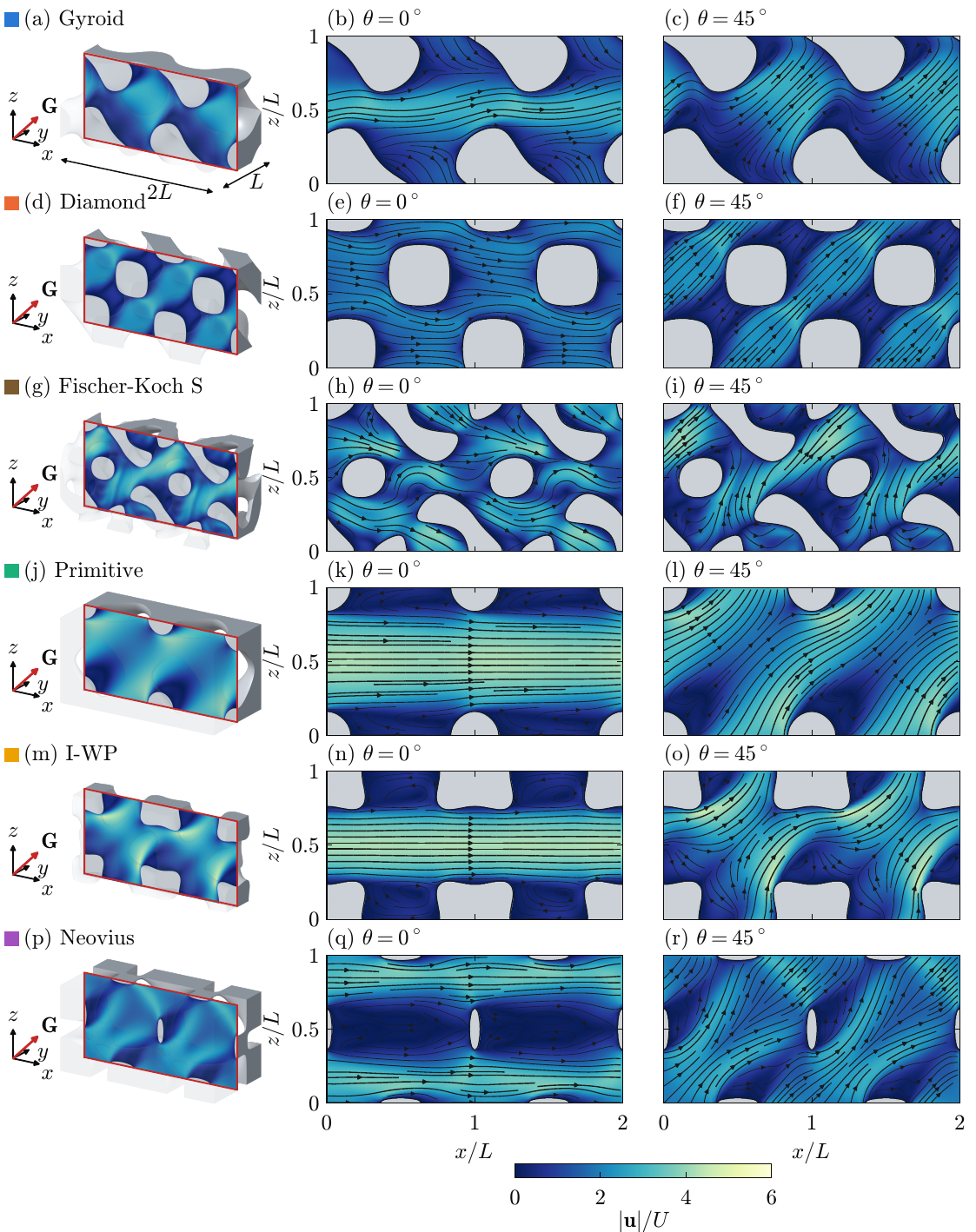}
\caption{Mean flow at $Re=300$ in lattices of porosity 0.65. Left, two cells of each lattice cut at the plane of the sections (red frame). The solid is opaque behind the plane and transparent in front of it, and the plane carries the speed for $\theta=45^\circ$. The red arrow is the force $\boldsymbol{G}$. Middle and right, in-plane speed $|\boldsymbol{u}|$ and streamlines of the mean flow in this $x$--$z$ plane for $\theta=0$ and $45^\circ$. Solid is grey. The plane is that of largest open area, at $y/L=$~0.13, 0.13, 0.10, 0.48, 0 and 0.42 from top to bottom. The lattice repeats along $y$ and is drawn from half a cell in front of the plane to half a cell behind it.}%
\label{fig:turnedflow}
\end{figure}

This behaviour originates in the alignment of the throats, since at $\theta=0$ the jet issuing from one throat enters the next with little exchange with the fluid in the chamber (figure~\ref{fig:turnedflow}k,n). When the force is rotated, the jet misses the next throat, impinges on the wall and breaks up (figure~\ref{fig:turnedflow}l,o). The kinetic energy that the aligned jet would carry over is then dissipated in every cell. In the two-dimensional counterpart described by \citet{Agnaou2017}, the flow along the axis of an array of cylinders passes between the recirculation zones as in a straight channel, whereas at $45^\circ$ it encounters constrictions and enlargements in turn. A jet in a three-dimensional network no longer reaches the next throat once it is displaced by the width of a throat over the length of a cell, which explains why a small angle is sufficient. In perforated plates in series the loss depends on the alignment of the holes in the same way, provided that the plates are close \citep{LaRosa2021}.

The mechanism is not specific to TPMS networks. In the square array of cylinders of \citet{KochLadd1997} the wake along the axis bridges the gap to the next cylinder and shelters it, and rotation of the force by $39^\circ$ increases the drag 2.5 times (crosses in figure~\ref{fig:rotation}d). This rise is close to that of the Primitive, although one medium consists of bodies and the other of throats. The inertial drag of the dense cubic array of spheres of \citet{HillKochLadd2001b} likewise changes little between 22.5 and $45^\circ$ after a steep rise from the axis. The Neovius shows the opposite trend, because along the axis its struts face the flow and shelter large pockets of almost stagnant fluid (figure~\ref{fig:turnedflow}q). An oblique flow sweeps through these pockets and uses more of the cross-section, which lowers the drag.

In the tortuous networks the fluid is redirected in every cell regardless of the direction of the force. The drag therefore varies less, by up to 26\,\% in the Gyroid, 28\,\% in the Diamond and 14\,\% in the Fischer--Koch~S. The turbulent flow computed by \citet{ZhangT2023} at a porosity of 0.90 shows nearly the same behaviour (plus signs in figure~\ref{fig:rotation}a,b). Their pressure gradient rises by a third in the Gyroid, mostly up to $22.5^\circ$, and by a quarter in the Diamond, with the maximum near $30^\circ$ as here. The two studies differ at $45^\circ$ in the Diamond, where their drag returns to that of the axis, but much of this difference is an effect of the porosity (supplementary material). In the sheet Gyroid of \citet{LiXiaolong2026} the friction at $45^\circ$ is lower than along the axis, whereas it is higher both here and in \citet{ZhangT2023}, a discrepancy whose cause remains unresolved.

The body diagonal behaves differently from the directions within the $x$--$z$ plane. At $Re=300$ the drag along it is 1.6 times that along the cell axis in the Diamond but only 0.76 times in the Gyroid, although the two have nearly the same drag along the axis. This contrast is consistent with the geometry, since no straight line passes through the fluid of the Diamond along the body diagonal. In the Gyroid 16\,\% of the area normal to it is open to such lines, almost as much as along the axis. The influence of direction is therefore not negligible in either group of networks, and the orientation in which a lattice is printed can change its pressure drop as much as a sizeable change of its porosity.

\begin{figure}
\centering
\includegraphics[width=\textwidth]{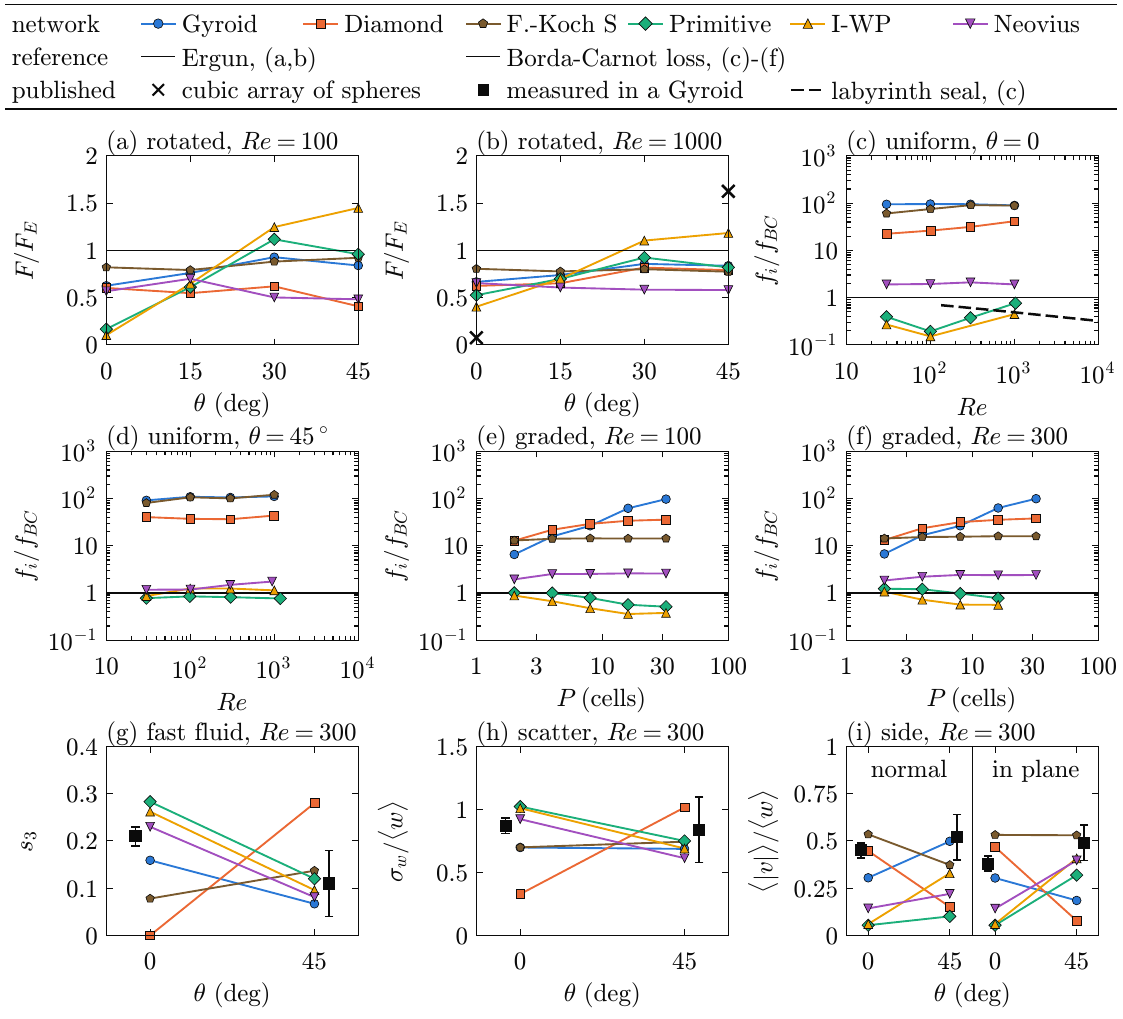}
\caption{Inertial drag relative to published reference values. (a,b) Forchheimer coefficient $F$ of (\ref{eq:R}) at $Re=100$ and 1000 in rotated lattices of porosity 0.65, divided by that of the equation of \citet{Ergun1952} at the same porosity. The crosses in (b) are the cubic array of spheres of \citet{HillKochLadd2001b} at a porosity of 0.486. (c,d) Inertial part of the drag divided by the Borda--Carnot loss (\ref{eq:borda}) in uniform lattices of porosity 0.40 (0.45 for the Primitive, 0.50 for the Neovius) at $\theta=0$ and $45^\circ$. The dashed line in (c) is the fraction of the kinetic energy that is lost between two teeth of a labyrinth seal in the model of \citet{Suryanarayanan2009}. It is drawn for a clearance of 0.0375 tooth spacings, with $Re$ based on the clearance. (e,f) The same ratio for a streamwise sawtooth gradient over the full range, with a period of $P$ cells. (g--i) Mean velocity in lattices of porosity 0.65 at $Re=300$, with the force along the axis and rotated by $45^\circ$. Squares with error bars are the values measured by \citet{Merbach2026} in a Gyroid network of porosity 0.70 at $Re\approx125$. Lines connect the two directions as a guide only. (g) Fraction $s_3$ of the fluid in which the velocity $w$ along the mean flow is larger than $3U$. (h) Standard deviation $\sigma_w$ of $w$ divided by its mean over the fluid. (i) Mean magnitude of the side velocity $v$, normal to the plane of rotation (left) and in this plane (right), divided by the mean of $w$.}
\label{fig:jetloss}
\end{figure}

Two reference values quantify the exceptional character of the axis, of which the first is the packed bed, with which \citet{Kim2026} compared their lattices. Along the axis at $Re=100$ the coefficient $F$ of (\ref{eq:R}) is only 0.17 times the packed-bed value $F_E$ in the Primitive and 0.10 times in the I-WP (figure~\ref{fig:jetloss}a). At $30^\circ$ it is 1.1 and 1.25 times $F_E$, whereas the other four networks lie between 0.4 and 0.95 at every angle. The low drag of the Primitive and the I-WP, below that of a packed bed, is therefore confined to flow aligned with the principal lattice axes and does not characterise the medium as a whole. The cubic array of spheres of \citet{HillKochLadd2001b} shows the same behaviour (crosses in figure~\ref{fig:jetloss}b), with 0.08 times the coefficient of Ergun along the axis, 1.6 times along the diagonal and a directional mean close to Ergun's value. The drag itself is compared with Ergun's law, which contains no direction, in the strips $f_E$ of figure~\ref{fig:rotation}. From $Re=30$ onwards this law is within about 25\,\% of the drag of the Primitive and the I-WP at 30 and $45^\circ$, but it greatly overestimates the drag along the axis. In these networks geometric order therefore reduces the inertial drag only in the directions in which the throats are aligned.

The second reference is the kinetic energy of the jets. If a jet lost all of this energy between a throat and the next chamber, as in a sudden expansion, the drag would exceed its creeping-flow value by the Borda--Carnot loss, \begin{equation}
f_{BC}=\frac{1}{2P}\sum_j\left(\frac{1}{a_j}-\frac{1}{A_j}\right)^2,
\label{eq:borda}
\end{equation}
where $a_j$ is the open fraction of the section at the $j$th throat plane and $A_j$ that of the widest section behind it. The sum is taken over the throat planes in $P$ cells, with $P=1$ in a uniform lattice. The inertial part of the simulated drag, $f_i=f-L^2/(K\,Re)$, is 20 to 120 times $f_{BC}$ in the tortuous networks (figure~\ref{fig:jetloss}c,d), which indicates that their drag results from the redirection of the streams and not from their expansion.

In the pore--throat networks the two quantities are of the same order, and their ratio measures the fraction of the kinetic energy that is lost. Along the axis of the Primitive of porosity 0.45 this ratio is 0.2 at $Re=100$, so that four fifths of the energy are carried over to the next throat, whereas at $45^\circ$ it is 0.8. An analogous carry-over is well known in straight-through labyrinth seals, where it increases the leakage \citep{Suryanarayanan2009}. The jet in a seal spreads less as the Reynolds number increases, and the fraction lost decreases steadily (dashed line in figure~\ref{fig:jetloss}c). The Primitive and the I-WP follow this trend along their axes only up to $Re=100$, and in the Neovius, whose struts obstruct the jets, the loss is complete in every direction.

The estimate (\ref{eq:borda}) assumes a shape of the jets, whereas the computed velocity field provides the energy budget without this assumption. The kinetic energy carried by the mean flow is
\begin{equation}
\mathcal{E}=\frac{1}{U^3}\left\langle(\overline{\boldsymbol{u}}\cdot\boldsymbol{n})\left(\tfrac12|\overline{\boldsymbol{u}}|^2+k\right)\right\rangle,\qquad f\cos\delta=\mathcal{E}\,\frac{L}{\ell_c},
\label{eq:carry}
\end{equation}
per unit mass that crosses the lattice, in units of $U^2$, where $\overline{\boldsymbol{u}}$ is the time mean of the velocity. The second relation defines the carry-over length $\ell_c$. Since the force does work at the rate at which the flow dissipates energy, $\ell_c$ is the distance over which the flow dissipates as much energy as it carries. A low drag can therefore arise in two ways, either because the flow carries little kinetic energy or because it retains this energy over a long distance.

\begin{figure}
\centering
\includegraphics[width=\textwidth]{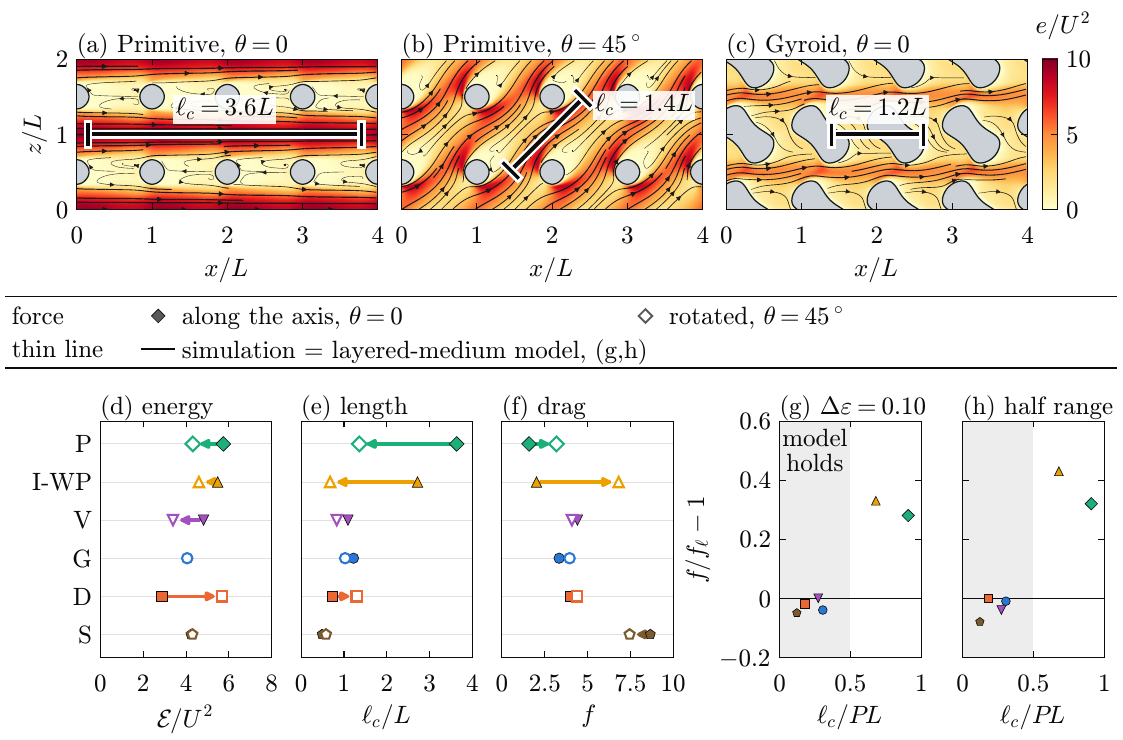}
\caption{Kinetic-energy carry-over length $\ell_c$ of (\ref{eq:carry}) at $Re=300$ and a porosity of 0.65. (a--c) Kinetic energy of the flow, $e=\tfrac12|\overline{\boldsymbol{u}}|^2+k$, with streamlines of the mean flow in the plane $y=0.48L$ of the Primitive and $y=0.12L$ of the Gyroid. The solid is grey. The bar shows $\ell_c$, the distance over which the flow dissipates as much energy as it carries, drawn to scale along the force. (d) Energy carried by the flow, (e) carry-over length and (f) drag, with $f\cos\delta=\mathcal{E}L/\ell_c$. Filled symbols are for the force along the axis and open symbols for the force at $\theta=45^\circ$, and arrows indicate the larger changes. (g,h) Departure of the drag of lattices with a streamwise gradient of period $P=4$ cells from the layered-medium model, against the carry-over length of the uniform lattice along its axis. Lengths are divided by the period. The gradients have an amplitude of 0.10 (0.075 for the Neovius) in (g) and cover half the porosity range in (h). In the grey area $\ell_c$ is shorter than half a period.}%
\label{fig:carry}
\end{figure}

The low axial drag is associated with the latter mechanism (figure~\ref{fig:carry}). At $Re=300$ and a porosity of 0.65 the carry-over length is 3.6 cells in the Primitive and 2.7 in the I-WP, and at $45^\circ$ it decreases to 1.4 and 0.7 cells (figure~\ref{fig:carry}e). The energy carried by the flow does not increase with rotation but decreases by a sixth to a quarter. The higher drag of the rotated lattice is thus caused by a more rapid dissipation and not by more energetic streams. In the other four networks the carry-over length lies between 0.5 and 1.3 cells in both directions and changes by less than a quarter, except in the Diamond. Rotation there doubles the energy carried and nearly doubles the length, so that the drag hardly changes. At $45^\circ$ the carry-over length does not exceed two cells in any network at any porosity computed (supplementary material, \S\,S5). Among the cases considered, kinetic-energy carry-over extending across several cells thus occurs only in the Primitive and the I-WP, and only when the force is aligned with their throats.

The change of the carry-over length with direction is well above its numerical uncertainty, and the uniform lattices of porosity 0.65 required no subgrid-scale model at this $Re$. Repeated simulations of the Primitive and the I-WP show that a different grid changes the kinetic energy of the flow by about 1\,\% and the drag by less than 4\,\%. A larger domain changes the drag by less than 5\,\%. Together with the resolution of the stored fields, these tests indicate an uncertainty below 10\,\% in $\ell_c$, whereas rotation reduces it by factors of 2.7 and 4. The values at minimum porosity depend on the closure and are less certain (supplementary material, \S\,S3).

Magnetic resonance measurements in a rotated Gyroid allow a direct comparison of the velocity field. \citet{Merbach2026} imaged water in a Gyroid network of porosity 0.70, along the axis and rotated by $45^\circ$, and the present fields were evaluated in the same way (figure~\ref{fig:jetloss}g--i). Rotation approximately halves the fraction of fluid that moves faster than $3U$, leaves the scatter of the velocity almost unchanged and increases the side velocity normal to the plane of rotation, in both the experiment and the simulation. The in-plane side velocity increases in the experiment but decreases in the simulation, and all measured values are higher than the simulated ones. The experiment therefore supports the predicted trend but not the magnitude, because its porosity differs, its Reynolds number is lower (about 125 against 300) and its pipe was less than four cells wide.

The flow through a Diamond network has been imaged along the axis by \citet{Clarke2023}, who found an even distribution over the channels, without the preferred paths of a packed bed. The highest velocity was only about 2.5 times the mean velocity in the pores. This is consistent with the simulated Diamond, in which none of the fluid moves faster than $3U$ along the axis (figure~\ref{fig:jetloss}g). The measured flow became unsteady between $Re\approx97$ and 146, and the simulated one hardly fluctuates at $Re=100$ and is unsteady at 300.

Comparison with the remaining networks reveals the geometric origin of this behaviour, since the fast fluid in the Gyroid and the Diamond follows the straight passages. The fraction of the section that is open to straight lines decreases from 19\,\% along the axis to 6\,\% at $45^\circ$ in the Gyroid, whereas in the Diamond it increases from 5 to 29\,\%. Fast fluid therefore appears in the Diamond only at $45^\circ$, the direction in which its carry-over length nearly doubles. In the Primitive, the I-WP and the Neovius the fast fluid follows the axis, and rotation removes more than half of it.

The same energy budget accounts for the increase of the friction factor of the Primitive and the I-WP with the Reynolds number. \citet{Kim2026} measured this increase along the axis of a sheet Primitive and of an I-WP network. They likened it to the transition in rough pipes and suspected large flow structures in the straight open passages as its cause. In their I-WP of porosity 0.55 the friction factor has its minimum near $Re=400$ and then increases by about a fifth, while the present values, interpolated to this porosity, have their minimum near $Re=300$ and increase by the same amount. Once the jets become unsteady, they break up before the next throat, and the trend observed in the seal reverses. The ratio $f_i/f_{BC}$ along the axis of the Primitive increases from 0.2 at $Re=100$ to 0.8 at $Re=1000$, and $f$ increases by 65\,\% between $Re=300$ and 1000. In the rotated lattice, where little kinetic energy is carried over, $f$ decreases by 12\,\% over the same interval, and at $Re=1000$ the drag along the axis and at $45^\circ$ are nearly equal. The increase in friction factor therefore reflects the progressive loss of the drag reduction associated with kinetic-energy carry-over. This interpretation implies that the increase should vanish in an experiment in which the lattice is rotated by $30^\circ$.

In contrast to the drag, the deflection remains small at finite Reynolds number. In the plane of the force it reaches a few degrees at $Re=30$ and at most about 10$^\circ$ at $Re=300$, even in the Primitive, whose drag more than doubles (figure~\ref{fig:deflection}d). In the limit of weak inertia the force is the gradient of a potential $\Phi(\boldsymbol{U})$. If this remained valid, the transverse force would follow from the angular derivative of the drag, and the deflection would be several times larger (figure~\ref{fig:deflection}f). At finite Reynolds number, however, the two components of the force have different origins, and the drag reflects the kinetic energy lost in each cell, which depends on whether the jet meets a wall or a throat. The transverse force reflects the net momentum redirected by the walls, and the contributions of opposite walls of a cubic cell largely cancel.

This behaviour differs markedly from that of two-dimensional media. When \citet{KochLadd1997} applied a force at $31^\circ$ to square arrays of cylinders, the flow was deflected towards the axis by up to $25^\circ$ at a solid fraction of 0.2. At a solid fraction of 0.4 it was deflected towards the diagonal by up to $10^\circ$ (crosses and plus signs in figure~\ref{fig:deflection}d). In aligned arrays of squares the flow follows the lanes between the obstacles from $Re\approx100$ onwards while the force is rotated by tens of degrees \citep{Aghaei2024}. This would correspond to a deflection of $-30^\circ$ in figure~\ref{fig:deflection}(d), several times that of any of the present lattices. A lane of a two-dimensional array is open along its whole length, so that a stream within it experiences no transverse force. In a three-dimensional network the lanes are interrupted by throats in all three directions, and a stream that is not aligned with them is broken up within one cell. Models of the deflection calibrated on arrays of cylinders therefore overestimate it for the lattices considered here, whereas a tensor fitted to the drag alone does not provide it at all.

In arrays of circular cylinders the flow can also leave a symmetry axis when the symmetric state loses its stability \citep{Srikanth2021}, which is not observed in the six uniform networks. With the force along a cell axis the mean flow remains within $0.4^\circ$ of it up to $Re=1000$ at every porosity computed (supplementary material).

\subsection{Effect of porosity}\label{sec:turned-porosity}

\begin{figure}
\centering
\includegraphics[width=\textwidth]{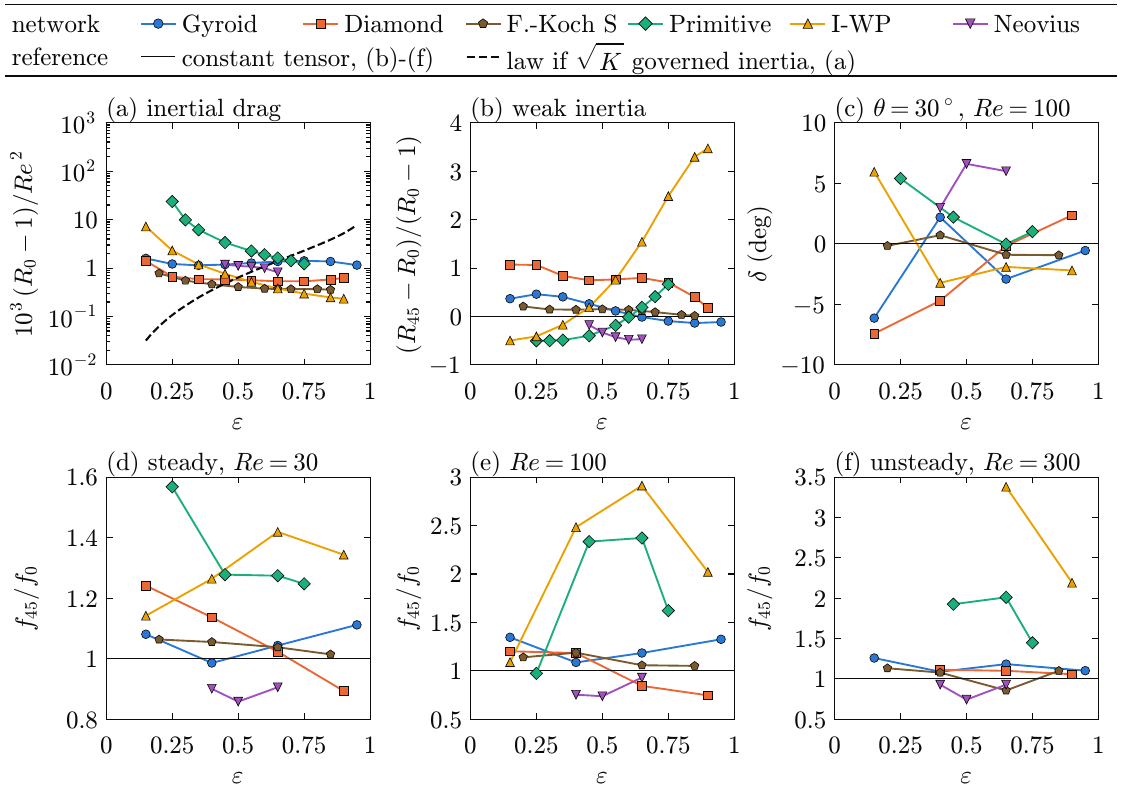}
\caption{Influence of porosity on the drag and deflection of rotated lattices. (a) Excess drag of aligned flow in the weak-inertia regime ($Re=1$). The dashed line shows the excess drag expected if $\sqrt{K}$ were the length that governs inertia, $(R_0-1)/Re^2\propto K$, evaluated with the permeability of the Gyroid and matched to its drag at a porosity of 0.65. The simulated lattices do not follow it. (b) Relative change of the excess drag from $\theta=0$ to $45^\circ$ in the same regime. (c) Deflection at $\theta=30^\circ$ and $Re=100$. (d--f) Drag at $\theta=45^\circ$ divided by that at $0^\circ$, for steady flow (d), for flow that is steady or unsteady (e) and for unsteady flow (f). At $Re=300$ the lattices of minimum porosity of $D$, $P$ and $I$ are omitted (supplementary material, \S\,S3). The lines at 0 in (b,c) and at 1 in (d--f) correspond to a Darcy--Forchheimer law with a constant tensor.}
\label{fig:porosity}
\end{figure}

The weak-inertia runs at eight porosities identify the length that governs the onset of inertia, when the excess drag is scaled with the cell Reynolds number as $(R_0-1)/Re^2$. In the tortuous networks this quantity changes by a factor of about two over the full porosity range (figure~\ref{fig:porosity}a), while the permeability changes by a factor of 100 to 300. If $\sqrt{K}$, the length in the usual Reynolds number of porous media, governed the inertial effects, the excess would grow in proportion to $K$. None of the six lattices follows this line, which is dashed in the figure.

A scaling estimate explains this observation, based on a passage of diameter $d$ and length $\ell$ that carries a velocity $u$ of order $UL^2/d^2$. The ratio of the acceleration over its length, $u^2/\ell$, to the viscous force, $\nu u/d^2$, is then $UL^2/(\nu\ell)$, independent of $d$. In a tortuous network the length of the passages is comparable to the cell at any porosity. The onset of inertia is therefore governed by the cell Reynolds number and not by one based on $\sqrt{K}$ or on the pore size. In the pore--throat lattices $\ell$ is the length of the throat, which decreases as the throat closes. The excess drag at the minimum porosity is accordingly more than ten times that at the maximum in the Primitive and the I-WP, whereas it changes much less in the Neovius, over a narrower range of porosity. A Primitive of low porosity thus leaves the Darcy regime at a much lower Reynolds number than a Gyroid of low porosity and the same cell size.

This estimate gives a geometric interpretation of two published results, the first of which is the inertial length of \citet{Pauthenet2018}. This length describes the onset, depends on the direction and vanishes in a straight duct, but no simple rule was found for it. The present results suggest that the relevant length is the distance over which a stream maintains its direction and cross-section. \citet{Strzelczyk2025} found that the critical Reynolds number based on $\sqrt{K}$ falls by almost three orders of magnitude as a cubic array of spheres is closed, and part of this reduction is that of $\sqrt{K}$ itself. In the tortuous networks the same number would fall by a factor of ten or more, although the cell Reynolds number at onset hardly changes. A Reynolds number based on $\sqrt{K}$ thus combines the effect of the pore size with that of inertia.

The sign of the anisotropy also depends on porosity and is therefore not a property of the network family (figure~\ref{fig:porosity}b). In the Gyroid the resistance along the face diagonal exceeds that along the axis at low porosity and falls below it at high porosity, with equality near a porosity of 0.65. The Primitive and the I-WP change sign in the opposite sense, near 0.6 and 0.42, because a straight path through the throats along the axis opens as the porosity increases. By the drag--deflection rule the deflection vanishes with the anisotropy, and at these porosities the lattice therefore remains isotropic at the first order of inertia, as in creeping flow.

\citet{Mallorie2024} observed a similar change of sign in arrays of cylinders rotated by a few degrees, in which the flow is deflected towards the axis or away from it depending on the gap and the Reynolds number. At weak inertia the sign of $R_{45}-R_0$ determines which of the two occurs. The porosity can therefore be selected to remove or to prescribe the directional dependence of the drag, which the choice of the family alone does not allow. The sign found at weak inertia does not always persist at higher Reynolds number. In the Gyroid of porosity 0.95 the drag along the diagonal is lower than along the axis at $Re=1$ but a third higher at $Re=100$ (figure~\ref{fig:porosity}e), where its wakes have become unsteady.

At finite Reynolds number the influence of rotation differs again between the two groups (figure~\ref{fig:porosity}d--f). In the tortuous networks rotation changes the drag by about a third at most, at every porosity. In the Primitive and the I-WP the increase is largest at medium porosity, where the drag at $Re=100$ more than doubles because well-formed jets are moved out of line with the throats. At the minimum porosity the increase nearly vanishes at this $Re$, within the accuracy of the runs (supplementary material, \S\,S3). This suggests that jets from nearly closed throats decay before they reach the next one. The carry-over length at the minimum porosity and $45^\circ$ is indeed only 0.2 to 0.5 cells at $Re=300$ in all six networks (supplementary material, \S\,S5). At the maximum porosity, where the throats are wide, the increase is again smaller, whereas the drag of the Neovius along the diagonal is lower than along the axis at every porosity. The deflection at $Re=100$ remains below $8^\circ$, and its sign changes with the porosity in the Gyroid, the Diamond and the I-WP (figure~\ref{fig:porosity}c).

The flow at the two ends of the porosity range is consistent with these differences (figure~S4 of the supplementary material). At the minimum porosity the fluid follows the passages whatever the direction of the force, with a peak of 26 to 41 times the superficial velocity at $\theta=45^\circ$ and $Re=300$. At the maximum porosity the solid is a sparse frame of struts, and the drag is that of wakes, which either shelter the next strut or miss it.

\section{Streamwise and transverse gradients}\label{sec:graded}

\begin{figure}
\centering
\includegraphics[width=\textwidth]{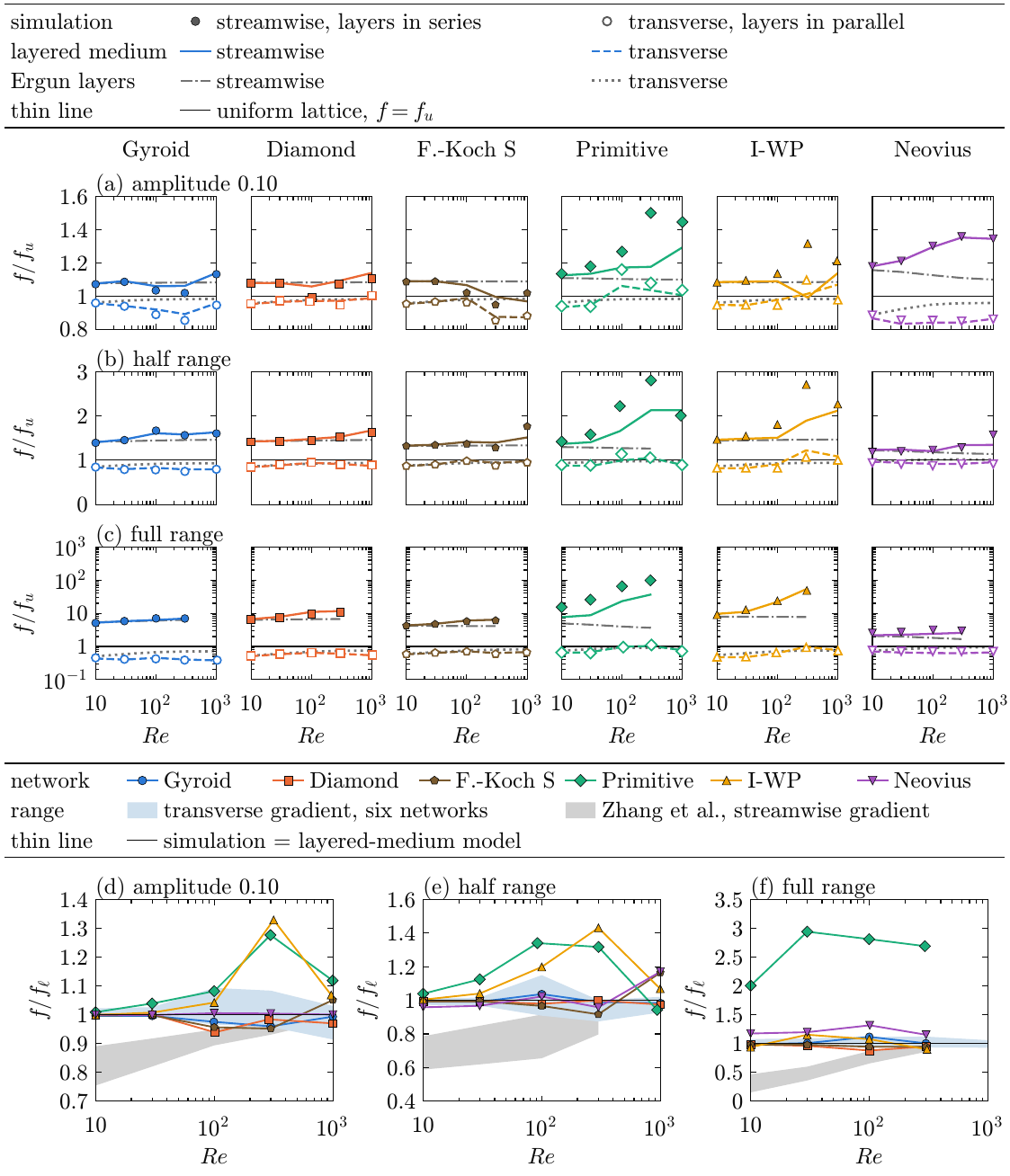}
\caption{Drag of sinusoidally graded lattices with a streamwise gradient (layers in series) and a transverse gradient (layers in parallel). (a--c) Drag divided by that of the uniform lattice of the same mean porosity, with one panel for each network. The coloured lines are the layered-medium model (\ref{eq:series}). In the grey lines every layer obeys the equation of \citet{Ergun1952} with the permeability of the lattice. (d--f) Drag divided by that of the layered-medium model. Coloured lines are streamwise gradients, and the blue bands are the range of the transverse gradients over the six networks. The grey bands are the range over the six networks of the rule of \citet{ZhangZ2025}, divided by the layered-medium model, for a streamwise gradient. This rule is a Darcy--Forchheimer law with the means of $K$ and $F/\sqrt{K}$ over the porosity. The amplitude $\Delta\varepsilon$ is 0.10 in (a,d), 0.075 for the Neovius. The gradient covers half the porosity range of each network in (b,e) and the full range in (c,f).}%
\label{fig:graded}
\end{figure}

Gradients along and across the force are considered first, because they isolate the effect of grading from that of the flow deflection and show whether the layers of a graded lattice act independently. Under a streamwise gradient the same flow rate must pass through every layer. Since the drag of a layer increases steeply as its porosity decreases, the additional resistance of the low-porosity layers exceeds the reduction in the high-porosity ones. The drag is therefore higher than that of the uniform lattice of the same mean porosity. Under a transverse gradient the fluid passes preferentially through the high-porosity layers, and the drag is lower. For the profile of amplitude 0.10 both effects are of the order of 10\,\% (figure~\ref{fig:graded}a). They increase rapidly with the amplitude, because the permeability decreases much faster towards the lower limit of the porosity than it increases towards the upper one. Over the full range at $Re=10$ a streamwise gradient increases the drag by a factor between 2.5 in the Neovius and 15 in the Primitive, whereas a transverse gradient reduces it by 25 to 55\,\% (figure~\ref{fig:graded}c).

Inertia amplifies this difference, and in the Primitive the factor approaches 100 at $Re=300$, so that the mean porosity alone is a poor indicator of the pressure drop of a strongly graded lattice. At a mean porosity of 0.55 the drag can be five times or half that of the uniform counterpart, depending on the orientation of the gradient. Layers that obey Ergun's law show the same signs and, at low Reynolds number, the same magnitude of the effect in five of the networks (dash-dotted and dotted lines in figure~\ref{fig:graded}a--c). Their factor hardly changes with $Re$, however, because in that law the inertial and the viscous drag increase together as the porosity decreases. The growth with $Re$ in the Primitive and the I-WP is therefore mainly due to the uniform reference lattice, whose jets dissipate little energy.

At low Reynolds number the layered-medium model (\ref{eq:series}) describes the gradients of amplitude 0.10 within 2\,\% in all six lattices, for both streamwise and transverse gradients (figure~\ref{fig:graded}d). This agreement is obtained although the porosity changes over only four cells, because the velocity in each pore is governed by the surrounding walls in this regime. For a transverse gradient the velocity of the layers follows the model up to $Re=300$ (figure~S5 of the supplementary material), and the agreement is comparable with that reported by \citet{ZhangZ2025} for strut lattices.

Simplified averaging rules are less accurate, such as that of \citet{ZhangZ2025}, who use one Darcy--Forchheimer law with the means of $K$ and $F/\sqrt{K}$ over the porosity for continuous streamwise gradients. This rule suited their turbulent flow, in which the pressure drop was dominated by the inertial term, which is additive along the flow. In viscous flow, however, the resistances of the layers are additive and not their permeabilities, and the rule falls below the layered-medium model. At $Re=10$ the difference is up to a quarter for the gradients of amplitude 0.10 and a factor of 2 to 6.5 for the full range (grey bands in figure~\ref{fig:graded}d--f). The inertial coefficient must also vary from layer to layer, although the single value assumed by \citet{Fourar2005} is adequate for the gradients of amplitude 0.10. Over the full range at $Re\geq100$ a single value removes between a quarter and more than half of the drag of the layered-medium model, because $F$ is largest in the low-porosity layers, which carry most of the loss.

\begin{figure}
\centering
\includegraphics[width=\textwidth]{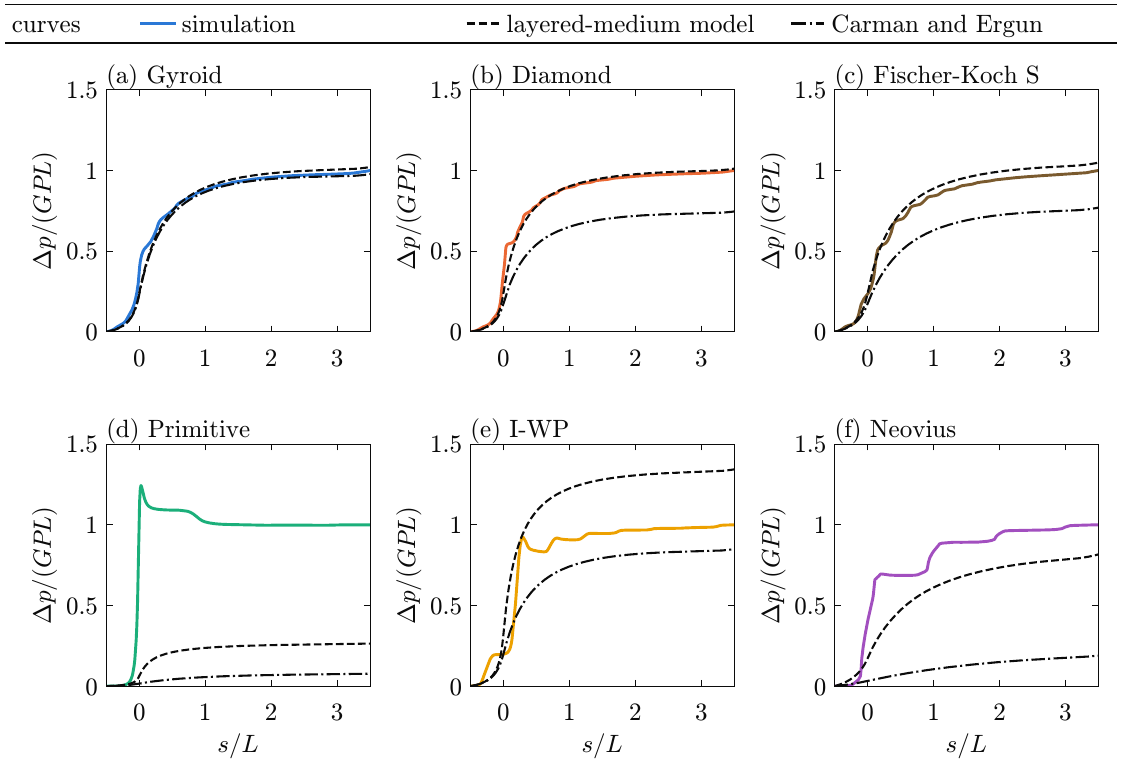}
\caption{Mean pressure along one period of a sawtooth-graded lattice at $Re=10$. The gradient is streamwise and positive and covers the full range of porosity, and the layer of minimum porosity lies at $s=0$. Solid lines are simulations and dashed lines the layered-medium model (\ref{eq:series}). Dash-dotted lines are layers with the permeability of \citet{Carman1937} and the inertial drag of \citet{Ergun1952}, which require no simulation data. All curves are normalised with the total pressure drop in the simulation.}
\label{fig:pressure}
\end{figure}

Over the full range the two groups of networks behave differently (figure~\ref{fig:graded}f). The tortuous networks follow the model within 5\,\% at $Re=10$ and within 13\,\% at $Re=100$, whereas the pore--throat networks do not. The distribution of the pressure along the flow explains this difference (figure~\ref{fig:pressure}). In the tortuous networks narrow and wide passages alternate several times within a cell and are staggered over the cross-section, so that the pressure decreases in many small steps along the smooth curve of the layered-medium model. For these networks even layers with the permeability of Carman and the inertial drag of Ergun, which require only the porosity and the surface, are a reasonable approximation (dash-dotted lines). They give the total pressure drop within 3\,\% in the Gyroid and within about 25\,\% in the other two. In the Primitive and the Neovius they give less than a fifth of it, because the surface contains no information on the throats.

In the Primitive all passages of a cell close in the same plane, and the pressure decreases in a single step at each such plane. Over the full range the step at the narrowest plane exceeds the pressure drop over the whole period, because part of it is recovered as the jet expands and the other three planes contribute little. The lattice thus acts as a series of orifice plates in a duct. This interpretation can be tested with the loss (\ref{eq:borda}) of a jet that dissipates all its energy behind each throat, which depends only on the open area of the section and contains no fitted constant. For the full range over two and four cells this loss gives the inertial part of the drag within 1\,\% at $Re=100$ and within 25\,\% at $Re=300$ (figure~\ref{fig:jetloss}e,f). The layered-medium model fails because it distributes the resistance of this plane over the surrounding cell and averages it with layers of higher porosity that contain no throat.

The I-WP and the Neovius lie between these limits. In the I-WP the two planes of throats of each cell are located a quarter of a cell away from the layer of minimum porosity, so that at low Reynolds number its drag is lower than the model predicts.

At finite inertia the accuracy of the model also depends on how the network transfers momentum from one cell to the next. In the tortuous networks the stream changes direction and divides at every node, so that little kinetic energy is carried over. The layered-medium model then remains within about 6\,\% up to $Re=1000$ for the gradient of amplitude 0.10. For the half range it remains within 6\,\% in the Gyroid and the Diamond and within 8\,\% up to $Re=300$ in the Fischer--Koch~S. The error of 17\,\% in the latter at $Re=1000$ may contain a contribution of the subgrid-scale model (supplementary material, \S\,S3).

The situation is different in the Primitive, in which the jet from one throat of the uniform lattice passes almost undisturbed through the next, which has the same width. This accounts for the low drag along the axis. In the graded lattice, however, successive throats differ in width. A jet that enters a narrower throat impinges on its rim, and one that enters a wider throat leaves a layer of slow fluid around it. The drag of the gradient of amplitude 0.10 therefore exceeds the layered-medium model by up to 28\,\%. In the I-WP, whose throats are aligned in the same way, the excess reaches a third at $Re=300$ and is small at the other Reynolds numbers. The failure of the model in these cases is thus not caused by a steep gradient but by the uniform lattice on which the model is based, in which all throats are of equal width.

The carry-over length of the uniform lattice distinguishes the two cases before any graded lattice is computed (figure~\ref{fig:carry}g,h). In four networks it is at most 1.2 cells, well below the gradient period of four cells, and for gradients up to the half range the layered-medium model holds within 8\,\% at $Re=300$. In the Primitive and the I-WP it is about three cells, close to the period, and the drag exceeds the model by 28 to 43\,\%. Local equilibrium therefore requires a carry-over length that is short compared with the period over which the porosity changes. For the lattices considered, a ratio below about one half serves as a guide, which is tested on all streamwise gradients in \S\,\ref{sec:sense-length}. The Primitive of amplitude 0.10 is near this ratio when its period is eight cells, and the model is then again within 5\,\% (\S\,\ref{sec:sense-length}). Whereas this condition concerns inertia, a second, geometric condition applies over the full range of porosity, namely that the throats sample the porosity profile finely.

Both limits are visible in figure~\ref{fig:jetloss}(e,f), in which the jets lose all their energy for periods of a few cells. As the gradient is stretched, the fraction lost decreases towards that of the uniform lattice, and at $Re=100$ it reaches one half in the Primitive and little more than one third in the I-WP. No such decrease occurs in the Neovius, which has no carry-over to recover. In the tortuous networks the inertial drag is about 7 to 100 times the loss at every period and results from the redirection of the streams, as in the uniform lattices.

The I-WP at $Re=300$ shows a further effect of the aligned throats, which is also found in the Primitive along its axis. Started from rest, the flow remains steady for 15 to 25 flow-through times of a cell and then becomes unsteady within a few of them, with a drag 65 to 85\,\% higher (figure~S3 of the supplementary material). \citet{HillKochLadd2001b} made a similar observation in cubic arrays of spheres, where apparently steady states along the axis later proved unstable. The slow growth of the disturbances suggests that each jet is confined by the jets of the neighbouring cells. In a component with only a few cells along the flow the transition may not be completed, and the pressure drop per cell would then be lower than in a longer one.

\begin{figure}
\centering
\includegraphics[width=\textwidth]{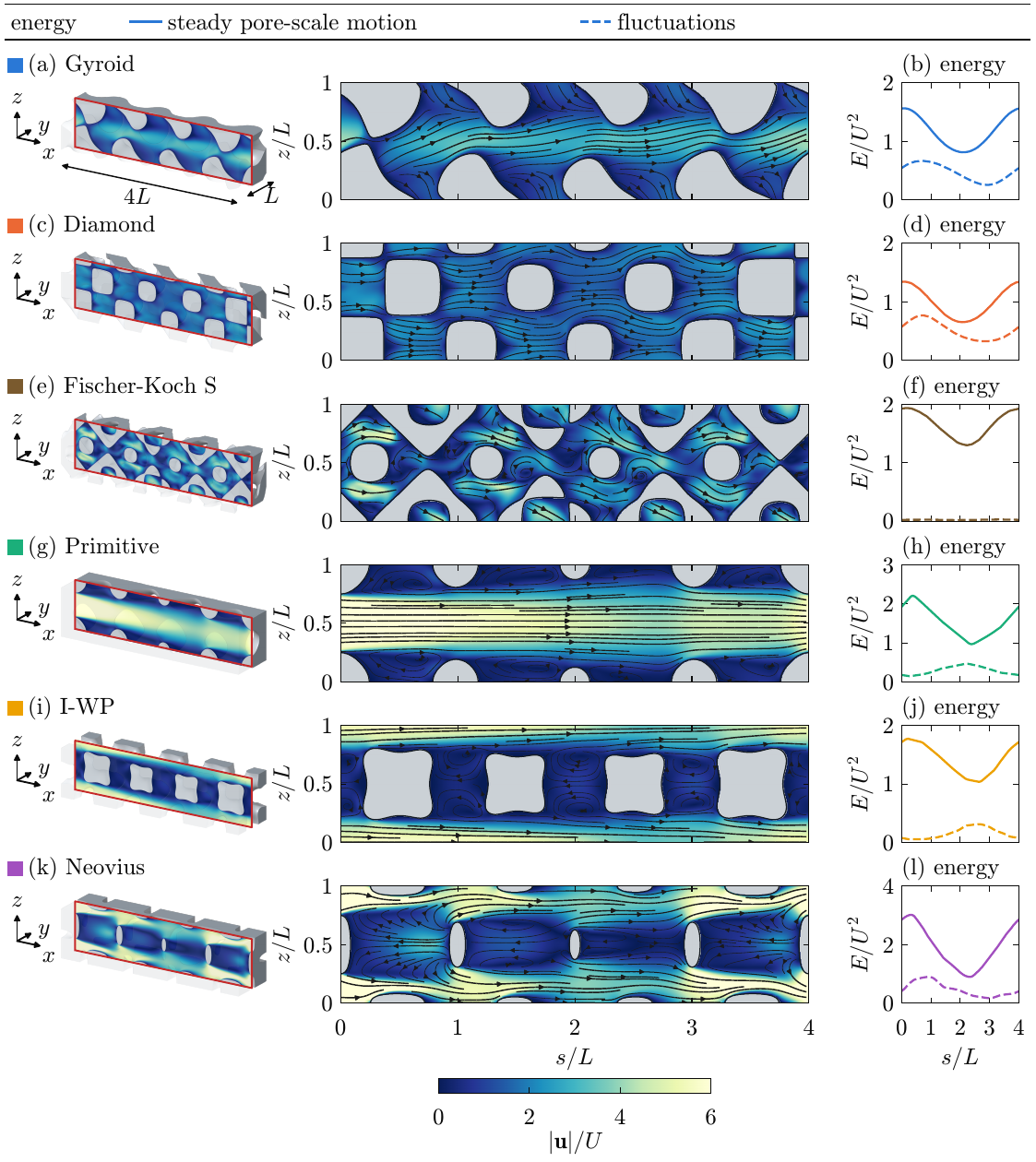}
\caption{Unsteady flow at $Re=300$ through lattices with a streamwise sinusoidal gradient of amplitude 0.10. The force points along $x$ and the coordinate $s=x$ starts at the layer of minimum porosity. Left, one period of four cells cut at the plane of the section (red frame), drawn as in figure~\ref{fig:turnedflow}. Middle, in-plane speed and streamlines of the mean flow in this $x$--$z$ plane, which is that of largest open area, at $y/L=$~0.13, 0.13, 0.13, 0.50, 0.50 and 0.50 from top to bottom. The colours saturate at $6U$. Right, kinetic energy $E$ of the steady pore-scale motion (solid) and of the fluctuations (dashed), averaged over the planes normal to $s$.}%
\label{fig:gradedflow}
\end{figure}

The profiles of the kinetic energy show the carry-over directly (figure~\ref{fig:gradedflow}). The energy of the steady pore-scale motion, $\tfrac12\overline{|\tilde{\boldsymbol{u}}|^2}$, follows the local porosity and is largest in the layer of minimum porosity. The energy $k$ of the fluctuations, by contrast, reaches its maximum about 0.7 cells downstream of that layer in the Gyroid and the Diamond, which is the distance required for the shear layers behind the narrow pores to break up. This displacement is of the order of the distance between two nodes of the network and is short compared with the gradient period. Direct simulations of uniform media have shown that the turbulent eddies are no larger than the pores unless the porosity is very high \citep{Jin2015,RaoJin2022}. The present delay is the counterpart of this limit in a medium that varies in space, since eddies of the size of a pore are advected over about their own length before they decay.

A mean quantity such as the drag can therefore follow the layered-medium model although the fluctuations do not. This distinction is relevant to components that rely on mixing, such as catalytic supports and heat exchangers, in which the strongest fluctuations are to be expected behind the layer of minimum porosity.
\section{Gradients oblique to the force}\label{sec:oblique}

\subsection{Permeability across and along the layers}\label{sec:oblique-creep}

\begin{figure}
\centering
\includegraphics[width=\textwidth]{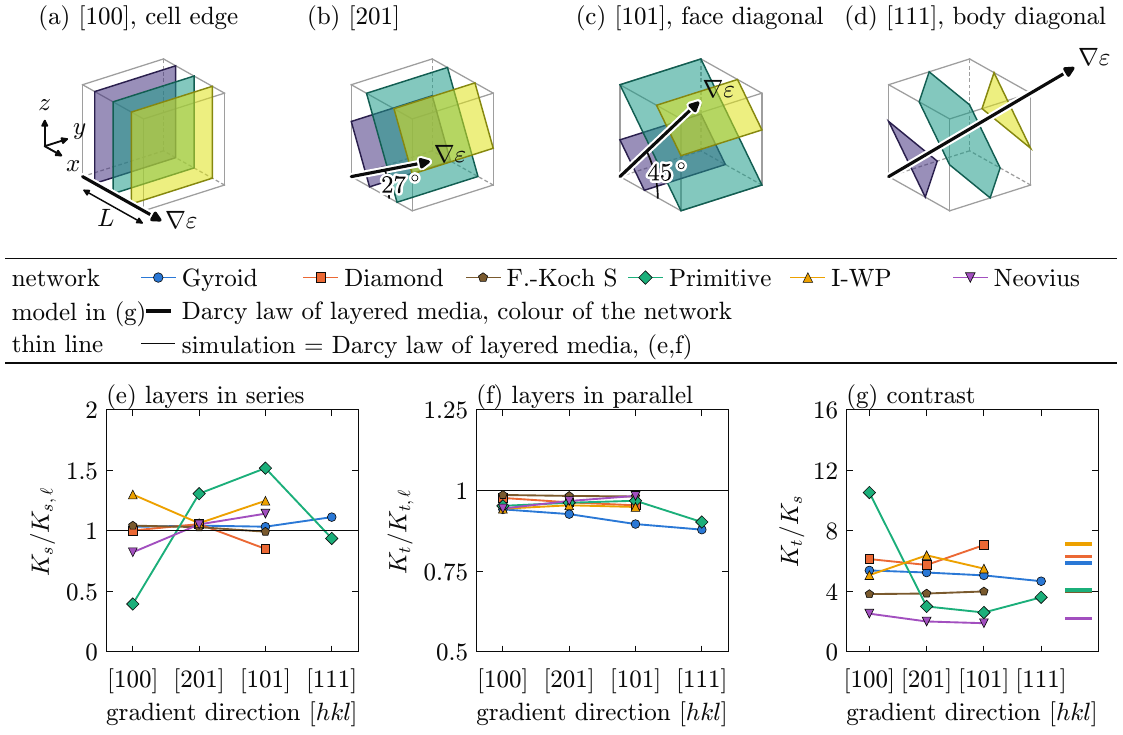}
\caption{Creeping-flow permeability of lattices graded over the full range of porosity, for gradients along different directions of the cell. (a--d) The four directions $[hkl]$, which have the components $h$, $k$ and $l$ along $x$, $y$ and $z$. The cube is one cell. The arrow is the gradient $\nabla\varepsilon$, and the coloured planes are layers of equal porosity, with lighter colours for a higher porosity. (e) Permeability $K_s$ across the layers (in series) and (f) $K_t$ along them (in parallel), divided by the Darcy law of layered media, which is the layered-medium model in creeping flow. (g) Contrast between the two, with the values of the Darcy law of layered media as bars at the right. The direction $[111]$ was computed for the Gyroid and the Primitive.}%
\label{fig:creep}
\end{figure}

In creeping flow a graded lattice is an anisotropic medium with two permeabilities, $K_s$ across the layers and $K_t$ along them. The simulations provide the full tensor, so that both can be compared with the layered-medium model for gradients in different directions of the cell (figure~\ref{fig:creep}). Along the layers the model value $K_t=\overline{K}$ exceeds that of the simulations by up to 12\,\%, because it neglects the momentum exchange between layers. In this exchange the slow fluid retards the adjacent fast fluid by more than it is accelerated itself. The difference is larger in the Gyroid than in the Fischer--Koch~S, whose narrower porosity range gives a smaller contrast between neighbouring layers.

Across the layers the tortuous networks follow the model within about 15\,\% for every direction of the gradient considered, whereas the Primitive does not. The permeability of the Primitive is 0.4 times that of the model when the gradient is along the cell axis and 1.5 times when it is along the face diagonal. The two lattices have the same porosity and nearly the same profile, yet their contrasts $K_t/K_s$ are 10.5 and 2.6. The resistance of the Primitive is concentrated in throats that lie in planes normal to the cell axes, and a gradient along the axis narrows all throats of a plane simultaneously and leaves the fluid no alternative path. A gradient along the diagonal gives neighbouring throats of a plane different widths, and the fluid passes through the wider ones. The resistance and the guidance of the flow in a graded lattice therefore depend both on the porosity profile and on its orientation relative to the cell. This orientation alone changes the contrast of the Primitive by a factor of four at the same solid volume.

\subsection{Deflection of the flow}\label{sec:oblique-steer}

\begin{figure}
\centering
\includegraphics[width=\textwidth]{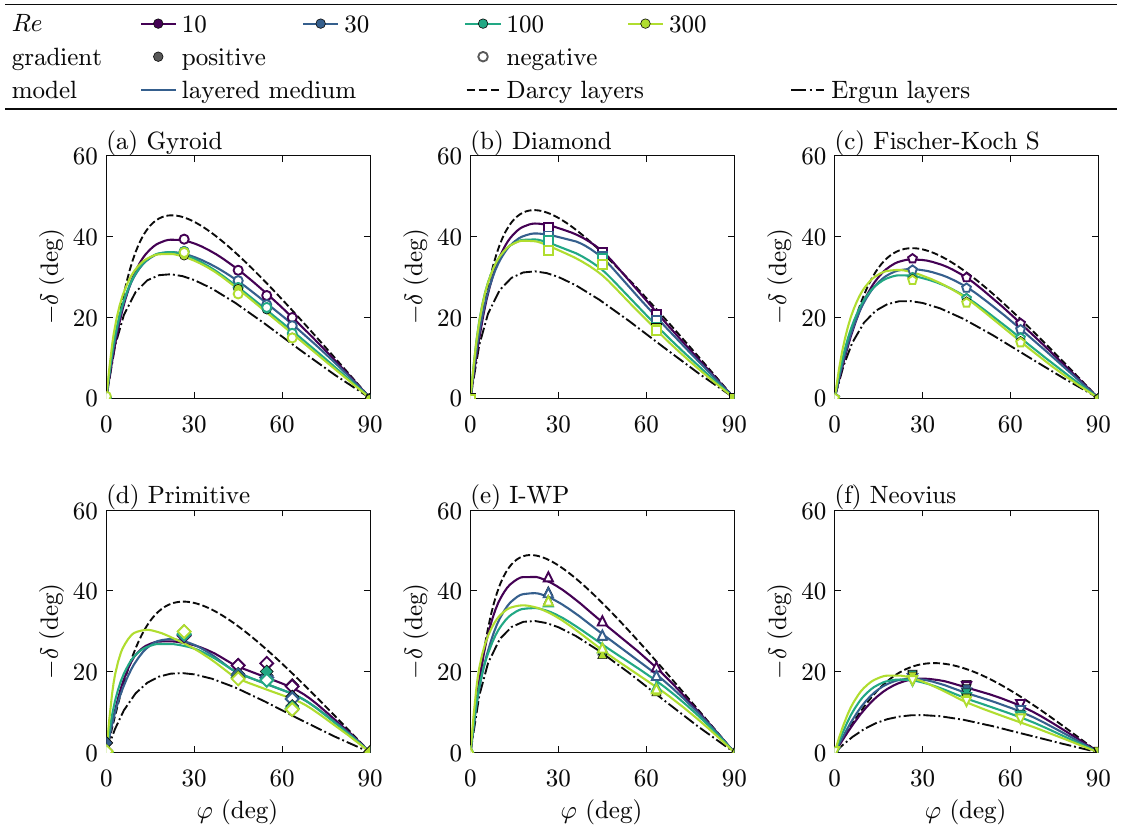}
\caption{Deflection of the mean flow by a sawtooth porosity gradient over the full range of each network, against the angle $\varphi$ between the gradient and the force. The flow is deflected away from the gradient, towards the layers of equal porosity. The symbols of the two signs nearly coincide, and the open ones are drawn on top. Solid lines are the layered-medium model (\ref{eq:local}) at the same $Re$ with direction-dependent drag, evaluated for each layer in the direction of its own velocity, including the difference found in creeping flow (\S\,\ref{sec:oblique-drag}). The dashed line is the creeping-flow limit with isotropic drag (\ref{eq:steer}), which is the Darcy law of layered media. The dash-dotted line represents layers at $Re=300$ that obey the equation of \citet{Ergun1952} with the permeability of the lattice. The points at $\varphi=55^\circ$ correspond to a gradient along [111], and those at the other angles to gradients in the $x$--$z$ plane.}
\label{fig:steering}
\end{figure}

When the layers of equal porosity are inclined to the force, the fluid can cross the low-porosity layers or follow the high-porosity ones along a longer path. Both occur, and the mean flow is deflected from the force towards the layers (figure~\ref{fig:steering}), by an angle an order of magnitude larger than that in a uniform lattice rotated by the same angle (\S\,\ref{sec:turned-finite}). In contrast to the latter, this deflection is also present in creeping flow, in which a uniform cubic lattice does not deflect the flow.

The magnitude of the deflection is determined primarily by the porosity range, which is widest in the tortuous networks and the I-WP. In these lattices the mean flow is deflected by 35 to $44^\circ$ at $\varphi=27^\circ$ and $Re=10$ and makes an angle of less than $30^\circ$ with the layers. In the Neovius, whose porosity can change by only 0.25, the deflection is half as large. Pore morphology has a comparatively weak influence on the maximum flow deflection under these conditions, beyond its effect on the admissible porosity range and hence on the contrast $K_t/K_s$. Theories of flow control with porous media require an anisotropic permeability that varies in space as prescribed \citep{Urzhumov2011}. The present results show that grading alone provides such a permeability in a cubic lattice that is isotropic in each of its cells. By (\ref{eq:steer}) a deflection of $44^\circ$ corresponds to a contrast of 5.5, and the full tensor follows from the porosity profile.

The dependence on the inclination of the layers follows (\ref{eq:steer}). The deflection is larger at $\varphi=27^\circ$ than at $45^\circ$ and decreases to half of its maximum at $63^\circ$, whereas for a weak gradient $27^\circ$ and $63^\circ$ would be equivalent. At small angles the force acts mainly against the low-porosity layers, and its small component along the layers is sufficient to drive the flow through the high-porosity ones. At large angles it is already nearly parallel to the layers, and little deflection remains.

\begin{figure}
\centering
\includegraphics[width=\textwidth]{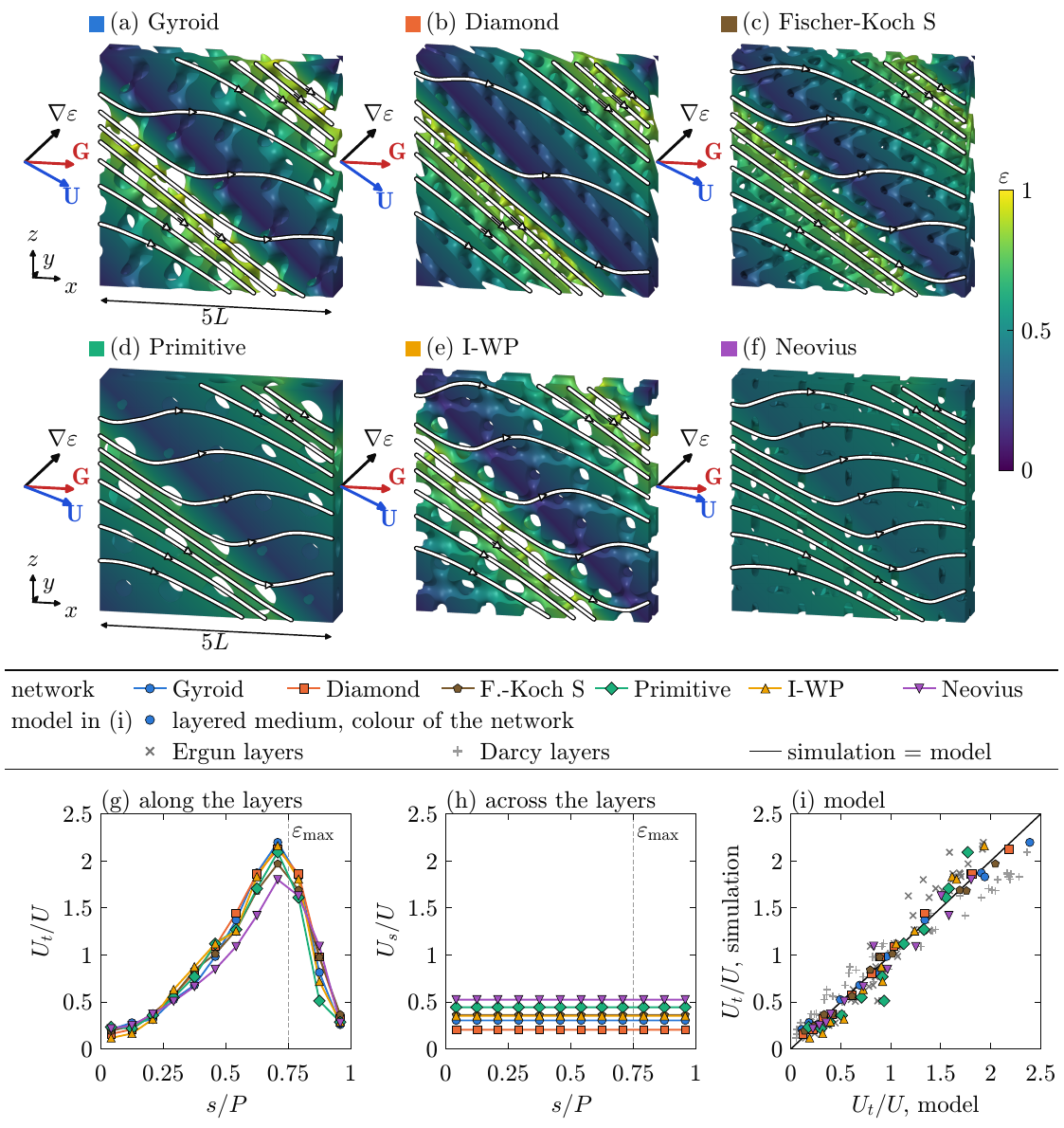}
\caption{Flow through lattices with a positive oblique gradient over the full range of porosity, at $\varphi=45^\circ$ to the force and $Re=300$. (a--f) Lattices of $5\times1\times5$ cells coloured by the local porosity $\varepsilon$. White lines are streamlines of the mean velocity of the layers, with the same flow rate between neighbouring lines. Arrows give the directions of the force $\boldsymbol{G}$, of rising porosity $\nabla\varepsilon$ and of the superficial velocity $\boldsymbol{U}$. (g) Mean velocity along the layers and (h) across them, over one period $P$ of the gradient. The porosity is lowest at $s=0$ and highest at the dashed line. Each value is a mean over the layer and over a distance of $P/5$ along the gradient, which is the spacing of the cells in this direction. (i) Velocity along the layers against the layered-medium model with direction-dependent drag (coloured symbols), layers that obey the equation of \citet{Ergun1952} and the Darcy law of layered media. On the black line the model gives exactly the simulated velocity.}%
\label{fig:paths}
\end{figure}

The velocity profiles across the layers show the origin of the deflection (figure~\ref{fig:paths}). Continuity requires the velocity across the layers to be the same in all of them, whereas the velocity along the layers is unconstrained and is 10 to 20 times higher near the maximum porosity than near the minimum. A streamline therefore crosses the low-porosity layers at a steep angle and turns when it enters the high-porosity layers, which it then follows. Streamlines of Darcy flow are refracted in the same way where the permeability changes, but here the refraction occurs within a single lattice and persists in unsteady inertial flow. The more porous half of the layers carries about four fifths of the flow along the layers. The mean flow combines this fast stream with the slow flow across the layers, and its direction therefore lies between those of the layers and the force.

The profiles of the six networks nearly coincide despite their different pore geometries, and the layered-medium model describes them without a fitted constant (figure~\ref{fig:paths}i). The Darcy law of layered media overestimates the velocity of the fast layers, because it neglects the inertial drag that limits them.

Inertia reduces the deflection, by between 2$^\circ$ in the Diamond and 9$^\circ$ in the I-WP from $Re=1$ to 100. The local velocity is highest in the high-porosity layers, where the drag increases with its square, whereas the slow flow along the low-porosity layers remains viscous. The contrast between the layers is therefore smaller than that of their permeabilities, and the creeping-flow limit (\ref{eq:steer}), which depends on the geometry alone, overestimates the deflection. The layered-medium model includes this effect and, in the form derived in \S\,\ref{sec:oblique-drag}, follows the simulations of all six networks (solid lines in figure~\ref{fig:steering}). Layers with Ergun's law underestimate the deflection at $Re=300$ (dash-dotted lines), because this law overestimates the inertial drag of the high-porosity layers (figure~\ref{fig:laws}c) and hence reduces the contrast too strongly. For manifolds and distributors that rely on graded porosity to spread a stream, these results indicate that the deflection is largest at low Reynolds number. At higher Reynolds number it cannot be inferred from permeabilities.

\subsection{Drag and the direction inside the layers}\label{sec:oblique-drag}

\begin{figure}
\centering
\includegraphics[width=\textwidth]{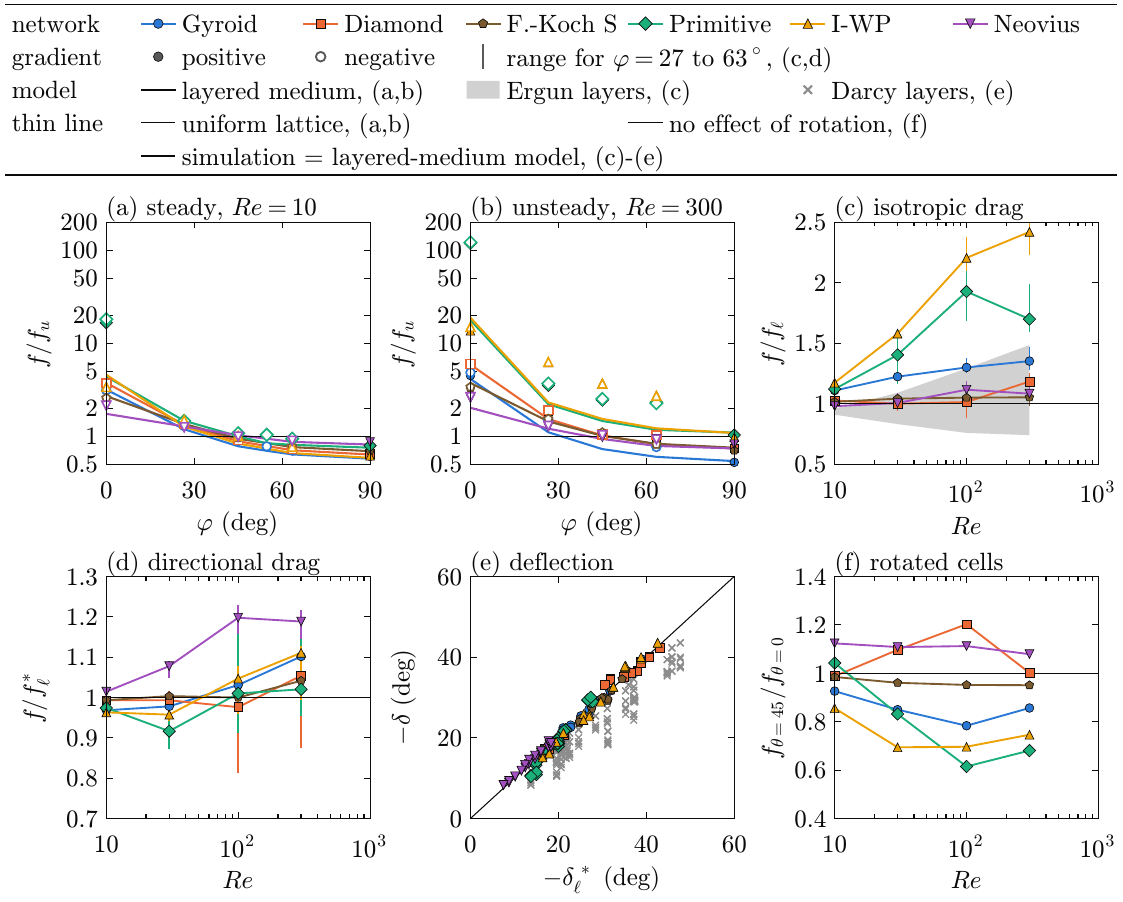}
\caption{Drag of lattices with a sawtooth gradient over the full range of porosity at an angle $\varphi$ to the force. (a,b) Drag in steady (a) and unsteady (b) flow divided by that of the uniform lattice of the same mean porosity. Symbols denote simulations and lines the layered-medium model (\ref{eq:local}) with isotropic drag. (c) Drag at $\varphi=45^\circ$ divided by that of the layered-medium model with isotropic drag. The grey band is the range of the same ratio over the six networks when the layers obey the equation of \citet{Ergun1952} with the permeability of the lattice. (d) Drag divided by $f^*_\ell$, that of the layered-medium model with direction-dependent drag. In this model the drag of each layer is evaluated in the direction of its own velocity and multiplied by the ratio found in creeping flow. Vertical bars span $\varphi=27$ to $63^\circ$. (e) Deflection against that of the same model, $\delta^*_\ell$, which contains the difference found in creeping flow. The grey crosses compare it with the Darcy law of layered media (\ref{eq:steer}). (f) Drag with the cells rotated by $45^\circ$ about $y$ divided by that with the cells aligned with the force, at the same gradient.}%
\label{fig:oblique}
\end{figure}

The drag decreases steeply as the layers are inclined (figure~\ref{fig:oblique}a,b). Over the full range of porosity at $Re=10$ a streamwise sawtooth gradient increases the drag of the uniform lattice by a factor between 2 and 18. At $\varphi=45^\circ$ this factor is already close to one in all six networks. Beyond this angle the drag of the graded lattice is lower than that of the uniform one, because the flow is redirected towards regions of higher porosity. In the tortuous networks and the Neovius this remains the case at $Re=100$, where the factor at $45^\circ$ is between 0.9 and 1.2. In the Primitive and the I-WP it increases to about 2.4, because the inclined layers deflect the flow away from the line of throats on which the low drag of these networks depends. A gradient at $45^\circ$ or more to the force, as a component may require for thermal or mechanical reasons, therefore causes little or no additional pressure drop in the tortuous networks up to $Re=100$.

The layered-medium model with isotropic drag, as in creeping flow, reproduces the drag of the Diamond, the Fischer--Koch~S and the Neovius within about 15\,\% up to $Re=100$. It underestimates that of the Gyroid, the Primitive and the I-WP, by a factor of about two in the last two at $Re=100$ (figure~\ref{fig:oblique}c). At most 14\,\% of the difference is already present in creeping flow (\S\,\ref{sec:oblique-creep}), and the remainder increases with inertia and originates within the layers. In the high-porosity layers, which carry most of the flow, the local velocity is not parallel to the mean flow. It runs almost along the layers, a direction that coincides with the face diagonal of the cells at $\varphi=45^\circ$. The theories of layered Forchheimer media \citep{Auriault2007,Lenci2022} do not contain this effect, because their layers are isotropic, and they were solved only for flow across or along the layers. Layers that obey Ergun's law are more accurate (grey band in figure~\ref{fig:oblique}c). In the median over the angles they give the drag of all six networks within about 30\,\% up to $Re=100$, since the drag of a packed bed is close to that of a lattice crossed along a diagonal.

The lattices for which the isotropic model fails are those whose drag along the face diagonal exceeds that along the axis (\S\,\ref{sec:turned}). This suggests a layered-medium model with direction-dependent drag, in which the drag of each layer is evaluated in the direction of its own velocity with the ratio obtained from the rotated uniform lattices. This ratio is available as a function of the direction of the force, which in a uniform lattice differs from that of the velocity by a few degrees only (\S\,\ref{sec:turned-finite}). Once the difference found in creeping flow is removed, the model describes all six networks within 15\,\% up to $Re=30$ at every angle considered (figure~\ref{fig:oblique}d). In the Primitive and the I-WP at $\varphi=45^\circ$ it reduces the error from a factor of about two to 8\,\% at $Re=100$ and 6\,\% at $Re=300$. In the Gyroid and the Fischer--Koch~S it gives the drag within 5\,\% at $Re=100$. In the Diamond and the Neovius, where the isotropic drag was already close, a difference of just under 20\,\% remains, which suggests that the carry-over between layers is no longer negligible there. The drag of an oblique gradient therefore depends on both the porosity of each layer and the direction in which its cells are crossed.

The orientation of the cells within an oblique gradient consequently provides a means of adjusting the drag independently of the porosity. Rotating the cells by $45^\circ$ at a fixed gradient and a fixed force aligns the flow in the high-porosity layers with the cell axes. At $Re=100$ it lowers the drag of the Primitive, the I-WP and the Gyroid by 39, 30 and 22\,\%, whereas it raises that of the Diamond by 20\,\% (figure~\ref{fig:oblique}f). The sign is consistent with the uniform lattices, since the first three have straight or less tortuous paths along the axis that the inclined layers would otherwise leave unused.

The direction-dependent drag also improves the prediction of the deflection, which the model with isotropic drag overestimates by about $10^\circ$ in the I-WP and the Primitive at $Re=100$. The isotropic model neglects the higher resistance of the high-porosity layers to flow along the diagonal. With direction-dependent drag the deflections of all networks, angles and Reynolds numbers collapse on one line within about $4^\circ$ (figure~\ref{fig:oblique}e). The drag and the direction of the flow through a lattice with an oblique gradient can therefore be estimated from two sets of data without a constant fitted to the graded lattices. These are the permeability tensor of the graded lattice in creeping flow and the drag of the uniform lattice at finite Reynolds number for a few directions. Creeping flow and the pore geometry can also replace the second set, through a drag law whose two inputs are the onset constant of inertia and the fraction of the pore volume with a free straight path along the flow. They give the drag of oblique and transverse gradients within 8\,\% in the median and the deflection within $1.5^\circ$ (\S\,S8 of the supplementary material).

The low-porosity layers are not stagnant, because the flux across the layers passes through their smaller pores (figure~S6 of the supplementary material). The mean pore velocity in the less porous half of the layers thus remains at two thirds to four fifths of that in the other half.

\subsection{Published laws and the range of the layered-medium model}\label{sec:oblique-range}

Table~\ref{tab:law} compares the published laws and the layered-medium model with the same simulations. The laws of Carman and Ergun for packed beds provide a first estimate for the tortuous networks. In the pore--throat networks their typical error is about two to three times as large, since the porosity and the surface contain no information on the throats. A law with a constant tensor cannot represent a rotation of the lattice, whereas the cubic law represents it almost exactly at $Re=1$, but the potential rule loses accuracy once the flow leaves this regime. The fits made for TPMS lattices are accurate within their range but apply to uniform lattices crossed along an axis.

For graded lattices the way in which the layers are combined is as important as the law of a single layer. The approximation based on mean coefficients yields the largest median error, which layers that obey Ergun's law reduce to a third in the tortuous networks and by a quarter in the pore--throat networks. With the drag of the uniform lattice in each layer, as in the theories of layered media \citep{Auriault2007,Lenci2022}, the median error is at most 7\,\% for every direction of the gradient. The Darcy law of layered media yields a median absolute deflection error of 5 to $6^\circ$, and the inclusion of inertia and of the local flow direction within the layers reduces it to less than $1^\circ$.

The remaining errors of the layered-medium model follow one pattern (table~S6 of the supplementary material). For a transverse gradient the layers act in parallel and each stream remains in its own layer, and the model holds within 12\,\% even over the full range of porosity and up to $Re=1000$. For a streamwise gradient the layers act in series, and the error is governed by the kinetic-energy carry-over from one layer to the next. In the three tortuous networks, where the carry-over is short (figure~\ref{fig:carry}), the error stays below 20\,\% at every amplitude and Reynolds number for a period of four cells. In the Primitive and the I-WP, whose jets run through aligned throats, the error increases with both the amplitude and the Reynolds number. For a gradient at $45^\circ$ the carry-over is less important than the direction in which the cells are crossed. Once this direction is included, the model is a useful estimate for all six networks up to $Re=100$, and at $Re=300$ the results remain within 19\,\% of it.

For design purposes, the data of the uniform lattice, including their directional dependence, are therefore sufficient to estimate the drag of the tortuous networks for all gradients considered whose period is at least four cells. For the Primitive and the I-WP they are sufficient only for transverse and oblique gradients, and a streamwise gradient requires a dedicated simulation or measurement.

\begin{table}
\centering
\begin{tabular}{llrr}
\toprule
Law & Quantity and cases & $G$, $D$, $S$ & $P$, $I$, $V$\\
\midrule\multicolumn{4}{l}{\textit{Uniform lattices}}\\
\citet{Carman1937}$^\dagger$ & $K$, all porosities & 26 (207) & 47 (1011)\\
\citet{Gajetti2025}, fits & $K$, $\varepsilon=0.30$--0.60 & 2 (3) & --\\
\citet{Gajetti2025}, fits & $F$ at $Re=100$, $\varepsilon=0.30$--0.60 & 9 (17) & --\\
\citet{Ergun1952}$^\dagger$ & drag, $\theta=0$ & 16 (257) & 46 (237)\\
\midrule\multicolumn{4}{l}{\textit{Rotated lattices}}\\
\citet{Ergun1952}$^\dagger$ & drag, all other directions & 15 (258) & 21 (136)\\
Darcy--Forchheimer, constant tensor & drag, all other directions & 8 (59) & 19 (70)\\
\citet{MeiAuriault1991}, cubic law & excess drag, $Re=1$ & $<1$ (9) & $<1$ (1)\\
\citet{Orgeas2007}, potential & $|\delta|$, $Re\geq7$ & $0.3^\circ$ ($10.7^\circ$) & $1.1^\circ$ ($16.1^\circ$)\\
\midrule\multicolumn{4}{l}{\textit{Graded lattices}}\\
\citet{ZhangZ2025}, mean $K$ and $F/\sqrt{K}$ & drag, streamwise & 12 (85) & 25 (80)\\
Layers of \citet{Ergun1952}$^\dagger$ & drag, streamwise & 4 (39) & 18 (96)\\
 & drag, transverse & 4 (86) & 9 (34)\\
 & drag, oblique & 11 (57) & 8 (40)\\
Darcy law of layered media (\ref{eq:steer}) & $\delta$, oblique & $5.3^\circ$ ($9.5^\circ$) & $6.4^\circ$ ($13.0^\circ$)\\
Layered-medium model of this paper & drag, streamwise & 2 (14) & 7 (66)\\
 & drag, transverse & 2 (7) & 3 (14)\\
 & drag, oblique, direction-dependent & 2 (23) & 5 (19)\\
 & $\delta$, oblique, direction-dependent & $0.4^\circ$ ($2.8^\circ$) & $0.7^\circ$ ($4.1^\circ$)\\
\bottomrule
\end{tabular}
\caption{Error of published laws and of the layered-medium model on the simulations, as the median and, in brackets, the largest error. Errors of permeability and drag are in per cent of the simulated value, and those of the deflection $\delta$ in degrees. A dagger marks laws of packed beds, which are extrapolated to the lattices. The inertial laws are used with the permeability of the lattice. Drag is tested at $Re=10$ to 1000 for uniform and rotated lattices, and for graded lattices up to the highest $Re$ computed. The oblique cases include the difference found in creeping flow (\S\,\ref{sec:oblique-drag}).}
\label{tab:law}
\end{table}
\section{Period and sign of the gradient}\label{sec:sense}

\subsection{Gradient period}\label{sec:sense-length}

\begin{figure}
\centering
\includegraphics[width=\textwidth]{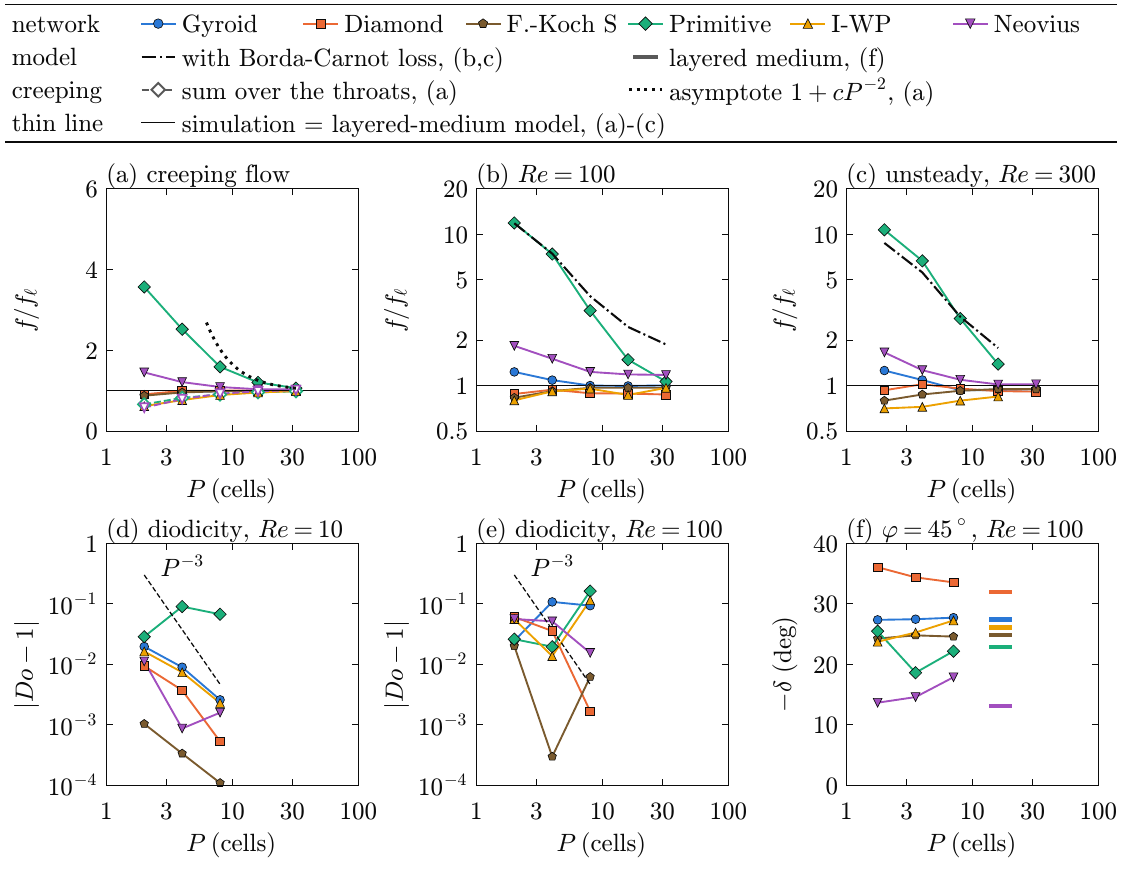}
\caption{Influence of the gradient period $P$ for a change of porosity over the full range of each network. (a) Creeping-flow drag of streamwise gradients divided by that of the layered-medium model. Dashed lines and open symbols show the drag divided by the sum over the throats, for the Primitive and the Neovius. The dotted line is the second-order asymptote (\ref{eq:length}), with $c$ from the Primitive at 32 cells. (b,c) Drag at finite Reynolds number divided by that of the model. The dash-dotted line adds the Borda--Carnot loss at the throats (\ref{eq:borda}) to the creeping-flow resistance of the graded Primitive. (d,e) Diodicity $Do=f_-/f_+$, with a line of slope $-3$. (f) Deflection at $\varphi=45^\circ$ against the period measured along the gradient. The bars at the right denote the model with direction-dependent drag of \S\,\ref{sec:oblique-drag}.}
\label{fig:length}
\end{figure}

The two conditions identified in \S\,\ref{sec:graded} raise the question of how long the gradient period must be for the layered-medium model to hold. To answer it, the same change of porosity is distributed over 2 to 32 cells (figure~\ref{fig:length}). In creeping flow all six networks approach the model as the period increases, although the magnitude of the difference varies greatly between them. The difference decreases by a factor of two to three for every doubling of the period, compared with the asymptotic factor of four predicted by (\ref{eq:length}) (dotted line in figure~\ref{fig:length}a). In the tortuous networks the model is accurate within 12\,\% even when the porosity passes through its full range and back within two cells, and within about 1\,\% over eight cells. In the Primitive the drag is 3.6 times that of the model over two cells, and 16 cells are needed to reduce the difference to about 20\,\%.

This difference arises because the resistance of a Primitive cell is concentrated in its throat, which occupies a small part of the cell length (figure~\ref{fig:pressure}d). A gradient over four cells contains only four throats, and the drag depends on the porosity at these four positions and not on its mean. A sum over the throats, each with the resistance of a uniform lattice at the porosity of its own position, is much closer to the simulations for short periods than the average (dashed lines in figure~\ref{fig:length}a). The two estimates bound the simulated drag and converge for long periods. In homogenisation for slowly varying media, which gives the layered-medium model at leading order \citep{Dalwadi2015}, the gradient period is measured in cells. The simulations show that the relevant unit is the spacing between constrictions, which differs between networks of the same cell size. The I-WP deviates from the model in the opposite sense, because its throats lie between the layers of minimum porosity.

At finite inertia the two groups of networks differ (figure~\ref{fig:length}b,c). For the tortuous networks considered, a gradient period of four cells is sufficient to predict the drag within 10\,\% at $Re=100$, since the error is 6 to 9\,\% over four cells and 12 to 23\,\% over two. The values at $Re=300$ are similar. Over 8 and 32 cells at $Re=300$ the Gyroid follows the model within 1\,\%, while differences of 12\,\% remain in the Diamond and of 3\,\% in the Fischer--Koch~S. The Neovius approaches the model slowly, from 83\,\% above it over two cells to 23\,\% over eight and 18\,\% over 32. Its jets carry kinetic energy over about one cell, which introduces a second length in addition to the spacing between constrictions.

In the Primitive and the I-WP the required period increases with inertia. In the Primitive at $Re=100$ the drag over the full range is still 3.1 times that of the model over eight cells and 1.5 times over 16, compared with 1.6 and 1.2 in creeping flow. Only a period of 32 cells brings it within 6\,\% of the model. The Borda--Carnot loss added to the creeping-flow resistance gives the drag over two and four cells within 1\,\% at $Re=100$ (dash-dotted line in figure~\ref{fig:length}b). From eight cells onwards it overestimates the drag, because neighbouring throats become similar and the jets begin to carry their energy over. The drag of the Primitive at $Re=100$ is therefore bounded by complete loss at each throat, which it reaches at the shortest periods, and by the layered-medium model, which it approaches at the longest. At $Re=300$ it is 2.8 times that of the model over eight cells and 1.4 times over 16.

The gradient of amplitude 0.10 shows how the model is approached. At $Re=300$ the drag of the Primitive is 2.0 times that of the model for a period of two cells, 1.3 times for four cells and within 5\,\% for eight. A jet passes undisturbed through the next throat only when the two throats are of nearly equal width, so that the throat width, and not only the resistance, must change little over the carry-over length. The throats of the I-WP are also aligned, but its two planes of throats per cell sample the profile twice as finely. At $Re=100$ its drag is 20\,\% below the model over two cells and within 15\,\% of it from four cells onwards. At $Re=300$ the drag is about 30\,\% below the model over two and four cells and 15\,\% below it over 16.

\begin{figure}
\centering
\includegraphics[width=\textwidth]{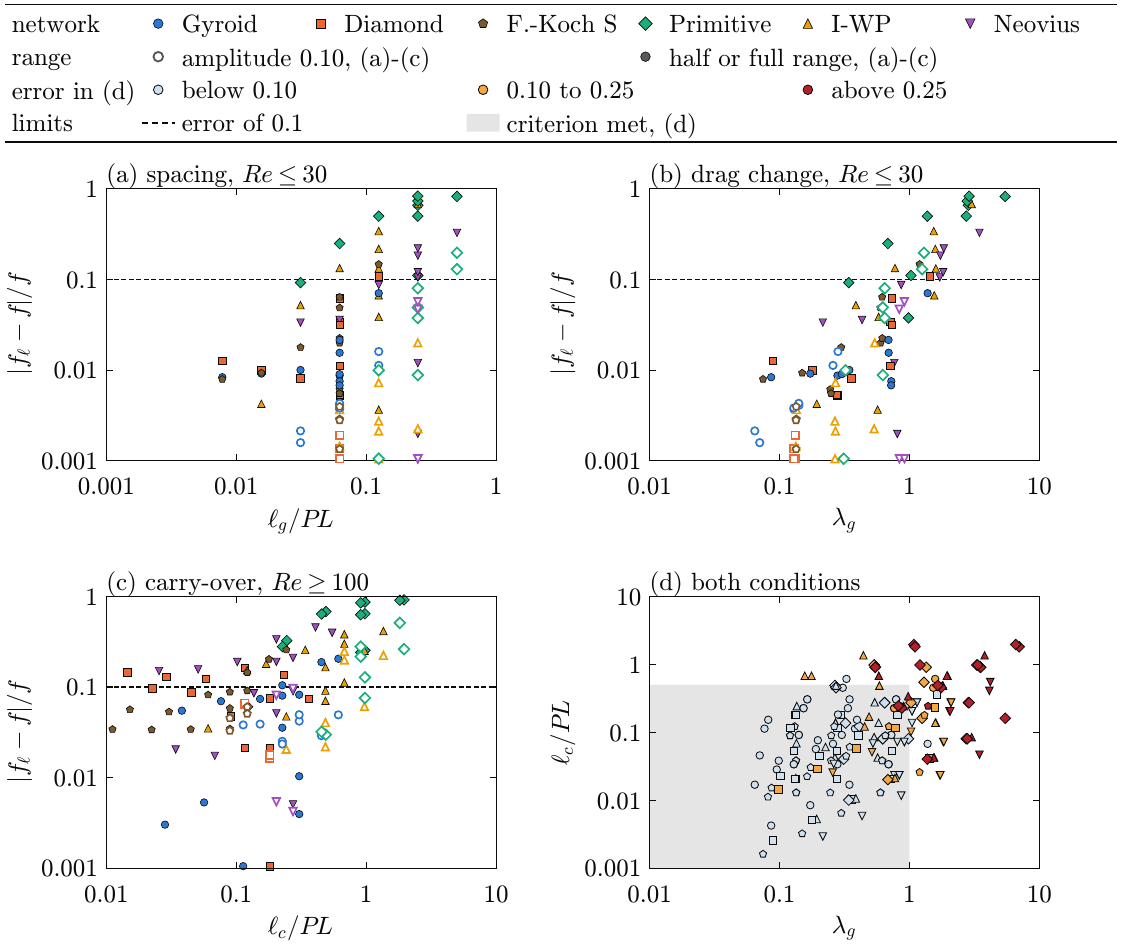}
\caption{Error of the layered-medium model for streamwise gradients, $|f_\ell-f|/f$, in relation to the two length scales of the uniform lattice. All six networks, sinusoidal and sawtooth profiles, periods $P$ of 2 to 32 cells and Reynolds numbers of 10 to 300 are included. (a) Error at $Re=10$ and 30 against the spacing between constrictions $\ell_g$ divided by the gradient period. (b) The same errors against $\lambda_g$ of (\ref{eq:lambdag}), the mean change of the logarithm of the layer drag from one constriction to the next. (c) Error at $Re=100$ and 300 against the carry-over length $\ell_c$ divided by the gradient period. In (a--c) open symbols are gradients of amplitude 0.10 (0.075 for the Neovius) and filled symbols those over half or the full range of porosity. Dashed lines mark an error of 0.1, and errors below 0.001 are drawn at 0.001. (d) All cases in the plane of the two parameters, with the symbols of (a) and colours giving the error. The shaded region is $\lambda_g\le1$ and $\ell_c/PL\le0.5$. The carry-over length is that of the uniform lattice of porosity 0.65 at the same $Re$ (\S\,S3 of the supplementary material).}
\label{fig:scales}
\end{figure}

The two conditions can be tested on the complete set of streamwise gradients. For this purpose the spacing between constrictions $\ell_g$ is defined as the period of the open area along the axis of the uniform cell. It equals $L/4$ in the three tortuous networks, $L/2$ in the I-WP and $L$ in the Primitive and the Neovius. The carry-over length is that of the uniform lattice of porosity 0.65 along the axis, at the Reynolds number of the graded lattice. The rotated lattices of all six networks were computed at this porosity, which thus provides a common reference that does not depend on the profile of the graded lattice. Figure~\ref{fig:scales} compares both lengths, as fractions of the gradient period $PL$, with the error of the layered-medium model in \nscale\ simulations at $Re\le300$. These comprise sinusoidal and positive sawtooth gradients in all six networks, with every range of porosity and periods of 2 to 32 cells.

At $Re\le30$ the ratio $\ell_g/PL$ bounds the error but does not determine it (figure~\ref{fig:scales}a). For the same ratio the error varies by more than two orders of magnitude between the networks and the ranges of porosity, because a given spacing matters only if the drag of the layers changes over it. The relevant quantity is the mean change of the logarithm of the layer drag from one constriction to the next,
\begin{equation}
\lambda_g=\frac{2\ell_g}{PL}\,\ln\frac{\max_s G_u}{\min_s G_u},
\label{eq:lambdag}
\end{equation}
where the factor 2 accounts for the rise and the fall within one period. The errors of all six networks follow a common trend when expressed as a function of this parameter (figure~\ref{fig:scales}b), and for $\lambda_g\le1$ the error at these Reynolds numbers exceeds 10\,\% in only two of \nscalelow\ cases. At $Re\ge100$ the carry-over length introduces a second condition (figure~\ref{fig:scales}c), which is most evident for the gradients of amplitude 0.10, in which the drag of the layers varies little. Their error remains below 10\,\% for $\ell_c/PL\le0.5$ and reaches up to one half beyond this limit.

Together the two conditions distinguish regimes of high and low predictive accuracy (figure~\ref{fig:scales}d). When $\lambda_g\le1$ and $\ell_c/PL\le0.5$, as in \nscalein\ of the \nscale\ cases, the median error is 3\,\%, and the error exceeds 20\,\% in only four cases. These are the Primitive over its full range with a period of 16 cells and the I-WP with a period of eight. When at least one condition is violated, in contrast, the median error is 22\,\% and the largest error exceeds 90\,\%. The two limits were chosen from the same simulations and are guides rather than sharp thresholds. They do not predict the sign of the error, which depends on the position of the constrictions relative to the layer of minimum porosity.

The sensitivity of this result to the reference porosity and to the individual networks was examined with the same simulations (supplementary material, \S\,S3). If $\ell_c$ is evaluated at the mean porosity of each graded lattice, or averaged over its porosity range, none of the \nscale\ cases changes its group. In the Primitive and the I-WP, in which this length matters most, it differs by less than 20\,\% between porosities of about 0.4 and 0.65 at $Re=100$ and 300. When each network in turn is left out and the limits are determined from the other five, they vary between 0.8 and 1.2 for $\lambda_g$ and between 0.5 and 0.8 for $\ell_c/PL$. Applied to the network left out, they give median errors of 3\,\% and 19\,\% for the two groups. The limit for $\ell_c/PL$ rests on the Primitive and the I-WP, however, and cannot be determined without them.

The influence of the sign of the gradient at $Re=10$ decreases with the period, beyond four cells at approximately the rate of (\ref{eq:length}) in most networks (figure~\ref{fig:length}d). At $Re=100$ the influence of the sign remains below 20\,\% and shows no clear trend up to eight cells (figure~\ref{fig:length}e). It reaches 22\,\% at $Re=300$ in the Primitive over eight cells, where the flow is unsteady and an expansion about a local state no longer applies. Of the three quantities the deflection is the least sensitive to the period, since at $\varphi=45^\circ$ it changes by less than $2^\circ$ in five of the networks when the period increases from 1.8 to 3.5 cells (figure~\ref{fig:length}f). A substantial flow deflection therefore does not require a long gradient period.

\subsection{Sign of the gradient}\label{sec:sense-sense}

Reversing the flow through a sawtooth-graded lattice has no effect in creeping flow, because the Stokes equations are linear in the force, but inertia breaks this symmetry. For a streamwise gradient of amplitude 0.10 the drag values of the two signs differ by less than 1.5\,\% up to $Re=30$ in all six networks and by a few per cent at higher $Re$. Up to $Re=30$ these differences are smaller than the grid error of either drag. Computing both signs on the same grid reduces the influence of common discretisation errors. At $Re=30$ a coarser grid gives the same sign in five networks, and in the Primitive and the I-WP the difference agrees within 5\,\%. The difference of 0.2\,\% in the Neovius is not resolved (supplementary material, \S\,S3). In the Primitive and the I-WP the difference also grows between $Re=4$ and 10 with an exponent of 2.5 to 3.0. This agreement with the predicted value of 3 provides additional evidence that the difference is physically meaningful. At higher $Re$ the differences are comparable with the uncertainty of the unsteady simulations and should be interpreted with caution. For an oblique gradient the difference appears two orders in $Re$ earlier, in agreement with \S\,\ref{sec:theory-reverse}. The influence of gradient reversal is generally weaker than that of gradient orientation, although drag differences reach 22\,\% over the full porosity range, and the sign that gives the lower drag is not the same in all networks.

Strong flow rectification requires substantially different flow structures in the two directions. In the obstacle array of \citet{Vezies2026} the streams are attached in one direction and form jets in the other, and the ratio of the drag values increases to 2.7. A graded lattice forms jets in both directions, since the fluid passes the same throats either way. The sign of the gradient can therefore be selected mainly according to other criteria, such as the position of the layer with the strongest mixing. The simulations and a comparison with published diodes are given in the supplementary material (\S\,S7).
\section{Discussion}\label{sec:discussion}

The drag laws available for the Primitive and the I-WP were obtained from the uniform lattice crossed along its axis. The present results show that this is a special state, in which equal and aligned throats allow the jets to retain their kinetic energy over several cells. Rotation, grading and the unsteadiness of the jets each interrupt this carry-over, and all three raise the inertial drag towards the same level, that of a complete loss at each throat. This single mechanism is consistent with three observations that were made separately. The drag of strut lattices is lowest along their straight passages \citep{Roper2013}, and a porosity gradient has a much stronger effect in the Primitive than in the Gyroid \citep{ZhangZeyu2027}. In the third, the friction factor of the aligned lattices increases with the Reynolds number \citep{Kim2026}. For this last observation the present fields support the suggestion of large flow structures in the open passages. These structures act through the loss of the energy that the steady jets carried over.

These findings differ in their range of applicability. The drag--deflection rule rests on symmetry alone and applies to any cubic medium, but only at the order $Re^2$. For two-dimensional arrays \citet{KochLadd1997} reported drag and deflection as separate functions of direction, and \citet{KimLee2001} reduced both to a few fitted constants, whereas the rule shows that at this order the two contain the same information. In the simulations it holds at $Re=1$ and loses accuracy beyond $Re\approx10$, where the drag reflects the energy that is lost and the deflection the momentum that the walls redirect. The carry-over interpretation, in contrast, is an inference from the computed energy budgets of six networks. The published data for spheres and cylinders are consistent with it, but the carry-over length has not been evaluated in those media.

Homogenisation requires a gradient period that is long compared with the cell, whereas the present results suggest that two characteristic lengths of the network provide a more informative description of the scale separation. The first is the spacing between constrictions, which must resolve the porosity profile even in creeping flow, and the second is the carry-over length, which becomes relevant at finite inertia. Both can be determined from the uniform lattice before a graded one is built. They explain why the layered-medium model is accurate within a few per cent in the strut lattices of \citet{ZhangZ2025} but underpredicts the drag of the Primitive by a factor of several. In the present data set the two conditions distinguish the streamwise gradients for which the model is accurate from the others (figure~\ref{fig:scales}d). Their numerical limits vary moderately when a single network is left out. That of the carry-over length rests mainly on the Primitive and the I-WP, however, so that both are guides that require confirmation in other networks.

The existing experiments constrain only part of these conclusions. Pressure-drop measurements are available for the aligned, uniform lattices, and velocity measurements in a rotated Gyroid support the trend of the flow field but not its magnitude. Neither the deflection nor the drag of a graded network has been measured in the regime considered here. A pressure-drop measurement in a rotated Primitive or I-WP would provide the most direct test, since the predicted increase of the drag exceeds a factor of two. The results also have implications for flows around porous bodies and over porous walls, in which the flow meets the cells at an angle that varies along the surface. The constant permeability and inertial tensors of most models \citep{Breugem2006,WoodHeApte2020} cannot represent this variation (supplementary material, \S\,S9).
\section{Concluding remarks}\label{sec:conclusions}

Pore-resolved simulations of six TPMS networks have been used to determine how rotation and porosity grading modify the drag and the direction of the flow, from creeping flow to a cell Reynolds number of 1000. The study comprises 2564 simulations in total, of which \nrun\ cover the \nlat\ combinations of lattice and direction in table~\ref{tab:cases}.

In the Primitive and the I-WP the low resistance to a force along a principal lattice axis arises from the retention of kinetic energy between successive constrictions. In the Primitive of porosity 0.45 up to four fifths of this energy are retained between adjacent throats at $Re=100$. At a porosity of 0.65 and $Re=300$, rotation of the force by $45^\circ$ reduces the carry-over length from 3.6 to 1.4 cells in the Primitive and from 2.7 to 0.7 cells in the I-WP. This loss of kinetic-energy carry-over provides a physical explanation for the pronounced directional dependence of the drag in both networks. At the same porosity and $Re=100$ the drag reaches 2.6 times its axial value at $30^\circ$ in the Primitive and 2.9 times its axial value at $45^\circ$ in the I-WP. The carry-over is also reduced when the aligned jets become unsteady, which accounts for the increase of the friction factor with the Reynolds number. In the weak-inertia regime, lattice symmetry determines the angular dependence of the inertial correction, so that the drag at 0 and $45^\circ$ is sufficient to determine both the drag and the flow deflection in any other direction.

A graded lattice behaves as a stack of uniform layers if the drag of the layers changes little from one constriction to the next and the carry-over length is short compared with the gradient period. When both conditions are met, the layered-medium model reproduces the drag of streamwise gradients with a median error of 3\,\% for $Re\le300$. In the tortuous networks a gradient period of four cells is sufficient to predict their drag within 10\,\% at $Re=100$. In the Primitive successive throats act as individual orifices, and the drag over the full porosity range exceeds the prediction by a factor of several unless the period is long. Oblique gradients deflect the flow by up to $44^\circ$ towards the layers of equal porosity. The layered-medium model describes this deflection, with a median error of less than $1^\circ$, and the associated drag when each layer is assigned the resistance corresponding to its local flow direction. Reversing the gradient changes the drag by at most 22\,\%, which is generally less than the effect of its orientation.

For architected components the relative orientation of the porosity gradient and the applied force is therefore the principal design parameter. In tortuous networks a porosity gradient at $45^\circ$ or more to the force redirects the fluid with little additional pressure drop up to $Re=100$, so that the porosity can be distributed according to mechanical or thermal requirements.

These conclusions apply to periodic lattices, whereas manufactured components can contain only a few cells and are often confined by walls, which would convert the deflection into a transverse force. The drag at minimum porosity and high Reynolds number depends on the subgrid-scale closure, and the limit for the carry-over length rests mainly on two networks. Measurements in rotated and graded lattices, a law for the carry-over between throats of different width and the consequences for heat and mass transport remain to be addressed.

\backsection[Supplementary material]{A document with figures S1--S9 and tables S1--S8, and a data archive are provided as ancillary files.}
\backsection[Acknowledgements]{The author acknowledges the use of resources provided by the Isambard-AI National AI Research Resource (AIRR) \citep{McIntoshSmith2024}. Isambard-AI is operated by the University of Bristol and is funded by the UK Government's Department for Business, Innovation, Science and Trade (DBIST) via UK Research and Innovation; and the Science and Technology Facilities Council [ST/AIRR/I-A-I/1023]. The author used the AI assistant Claude (Anthropic, \url{https://claude.ai}; Claude Opus 5 models) between August and December 2026 to assist with the preparation and management of a large number of numerical simulations, the post-processing of simulation data, the preparation of figures, the literature review, and the drafting and language editing of the text, including spelling and grammar corrections. The author reviewed and verified all AI-assisted outputs and takes full responsibility for the scientific content of the manuscript.}
\backsection[Funding]{This research received no specific grant from any funding agency, commercial or not-for-profit sectors.}
\backsection[Declaration of interests]{The author reports no conflict of interest.}
\backsection[Data availability statement]{The data of the 2564 simulations, the numbers behind each figure, the drag model of the uniform lattices with a script that predicts the drag and the deflection of rotated and graded lattices, and the code that generates the lattices are openly available on Zenodo at \refdoi{10.5281/zenodo.25660835}, the data under the licence CC~BY~4.0 and the code under the MIT licence.}
\backsection[Author ORCID]{M. Jadidi, \url{https://orcid.org/0000-0001-5104-1505}.}

\bibliographystyle{jfm}
\bibliography{references}
\end{document}